\pdfoutput=1
\documentclass[aps,prd,onecolumn,superscriptaddress,preprintnumbers,nofootinbib, a4paper,showpacs]{revtex4}

\usepackage{amsmath,bbm,latexsym,amssymb}
\usepackage{graphicx}
\usepackage{rotating}
\usepackage{color} 
\usepackage{multirow} 
\usepackage[T1]{fontenc} 
\usepackage{lmodern}
\makeatletter

\usepackage{booktabs}
\usepackage{mathrsfs}  
\usepackage{slashed}   
\usepackage{url}
\usepackage{units}
\usepackage{wasysym }
\usepackage{tikz}
\usepackage[compat=1.1.0]{tikz-feynman}
\usepackage{comment}

\usepackage{float}
\newcommand{\bea}{\begin{eqnarray}}
\newcommand{\eea}{\end{eqnarray}}

\newcommand{\be}{\begin{equation}}
\newcommand{\ee}{\end{equation}}
\def\beq{\begin{equation}}
\def\eeq{\end{equation}}
\newcommand{\ba}{\begin{eqnarray}}
\newcommand{\ea}{\end{eqnarray}}

 \def\ifmath#1{\relax\ifmmode #1\else $#1$\fi}

\makeatother

\usepackage{babel}

\usepackage{bbold}
\usepackage{physics}

\makeatletter
\renewcommand*\env@matrix[1][\arraystretch]{%
  \edef\arraystretch{#1}%
  \hskip -\arraycolsep
  \let\@ifnextchar\new@ifnextchar
  \array{*\c@MaxMatrixCols c}}
\makeatother

\usepackage{xparse}
\usepackage{xcolor}
\usepackage[hyperfootnotes=false]{hyperref}
\hypersetup{
    colorlinks=true,
    linkcolor=blue,
    filecolor=blue,      
    urlcolor=blue,
    citecolor=blue
}

\newcommand{\AddrCFTP}{%
 Departamento de F\'\i sica and CFTP, Instituto Superior T\'ecnico\\
 Universidade de Lisboa, 
          Av. Rovisco Pais 1, 1049-001 Lisboa, Portugal }

\def\gsim{\raise0.3ex\hbox{$\;>$\kern-0.75em\raise-1.1ex\hbox{$\sim\;$}}}
\def\lsim{\raise0.3ex\hbox{$\;<$\kern-0.75em\raise-1.1ex\hbox{$\sim\;$}}}

\allowdisplaybreaks

\begin{document}

\preprint{KA-TP-53-2026}

\title{Probing Dark CPV in the Inert C3HDM with Machine Learning} 
\author{Rafael Boto}\email{rafael.boto@kit.edu}
\affiliation{Institute for Theoretical Physics, Karlsruhe Institute of Technology,
Wolfgang-Gaede-Str. 1, 76131 Karlsruhe, Germany}
\author{T.~P. Rebelo}\email{tiagorebelo19@tecnico.ulisboa.pt}
\affiliation{\AddrCFTP}
\author{Jorge C.~Romão}\email{jorge.romao@tecnico.ulisboa.pt}
\affiliation{\AddrCFTP} 
 \author{João  P.~Silva} \email{jpsilva@cftp.ist.utl.pt}
 \affiliation{\AddrCFTP}

\today

%\pacs{14.60.Pq 12.60.Fr 14.60.St }
\begin{abstract}
We explore the complex three Higgs doublet model (C3HDM),
with the two additional doublets being inert.
By imposing a $\mathbb{Z}_2 \times \mathbb{Z}_2$ symmetry,
we define a model where the complex couplings provide a novel
source of CP violation (CPV) in the dark sector.
We develop all the theoretical constraints in detail.
We 
subject the model to collider and dark matter experimental constraints,
to delimit its allowed parameter space. Finally, we propose phenomenological
signatures to experimentally test this dark CPV, alongside
an exploration of the parameter space utilizing Machine
Learning and Evolutionary Strategies.
\end{abstract}

\maketitle

\newpage

\section{\label{Intro}Introduction}

Many current research themes lie at the intersection of three
questions left open by the Standard Model (SM) of particle
physics. Firstly, following the discovery of a fundamental
scalar particle, and given the replication of all other
fundamental fields, it is crucial to determine how many
fundamental scalars there are in nature
\cite{Aad:2012tfa,Chatrchyan:2012ufa}. Secondly, a variety of
astrophysical and cosmological observations indicate that
approximately 85\% of the matter content of the Universe
consists of dark matter (DM), whose nature remains unknown
\cite{Aghanim:2018eyx}. In the simplest scenarios, DM is
assumed to consist of a single particle species. More recently,
multi-component DM models have been
extensively considered
\cite{Boehm:2003,Cao:2007,Zurek:2009,Batell:2009,Profumo:2009,Aoki:2012ub}.
Thirdly, it is well known that neither the nature of the
electroweak phase transition nor the amount of CP violation
within the SM is sufficient to account for the observed
baryon asymmetry of the Universe
\cite{Morrissey:2012db}. Thus, new sources of CP violation
are desirable.

An interesting possibility is that such new sources of CP
violation reside in a multi-component dark sector. Since DM
particles have yet to be unequivocally identified in
laboratory experiments, despite increasingly stringent
constraints from direct detection experiments such as
LUX-ZEPLIN (LZ) \cite{LZ:2024zvo}, one must also search for
their virtual effects in CP-violating observables involving
SM particles. Particularly interesting examples are the
CP-violating form factors associated with the $ZZZ$ and
$ZW^+W^-$ vertices.

The CP-violating form factors associated with the $ZZZ$ and
$ZW^+W^-$ vertices have previously been studied in the
so-called complex two Higgs doublet model (C2HDM)
\cite{Grzadkowski:2016lpv,Belusca-Maito:2017iob} and in a
model with an inert doublet and a real singlet
\cite{Azevedo:2018fmj}.
Within the so-called complex three Higgs doublet model (C3HDM)
with two inert doublets,
the $ZZZ$ form factor was calculated for a particular case
\cite{Cordero-Cid:2020yba}, while the possibility of generating
a CP-violating $ZW^+W^-$ vertex was recently discussed in
Ref.~\cite{Keus:2026mll}. Both form factors have also been
investigated in the CP4-symmetric three Higgs doublet model, where they were shown
to vanish despite the presence of irreducibly complex
parameters in the scalar potential \cite{Haber:2018iwr}.
More generally, their relevance as probes of P-conserving
CP violation in extended scalar sectors has been discussed
in Ref.~\cite{Haber:2022gsn}. Here, we calculate both
form factors without imposing assumptions on the independent
parameters of the model.

The model considered in this work is a three Higgs doublet model
(3HDM) in which two of the scalar doublets are inert,
and therefore do not acquire vacuum expectation values.
We impose a $\mathbb{Z}_2 \times \mathbb{Z}_2$ symmetry, softly broken
to a residual $\mathbb{Z}_2$ symmetry, thereby allowing mixing between
the two inert doublets while ensuring the stability of the lightest
inert particle. Related constructions with two
inert doublets have been studied in the literature
\cite{Aranda:2019vda,Cordero-Cid:2020yba,Boto:2024tzp}.
In contrast with previous studies,
we do not impose additional relations among the parameters of the scalar
potential, such as those defining the dark democracy
or dark hierarchy limits
\cite{Aranda:2019vda,Cordero-Cid:2020yba}.
We thus consider the most general scalar potential compatible
with the imposed symmetry, allowing for independent complex parameters
and a correspondingly richer phenomenology.

The presence of complex parameters in the scalar potential,
together with the mixing induced by the soft symmetry-breaking term,
provides a source of CP violation in the dark sector.
In particular, the four neutral inert scalar states do not have definite CP quantum numbers,
and their couplings to the $Z$ boson allow transitions between
different neutral mass eigenstates.
This provides a direct manifestation of CP violation within the dark sector.
Although the inert scalars do not couple directly to Standard Model fermions,
their effects can nevertheless be transmitted to the visible sector
through loop-induced interactions.
In this work, we focus on the CP-odd form factors associated
with the $ZZZ$ and $ZW^+W^-$ vertices, which provide
complementary probes of CP violation originating
in an otherwise inaccessible sector.

A comprehensive phenomenological analysis of this model requires
a simultaneous treatment of theoretical consistency and the increasingly
stringent experimental constraints on extended scalar sectors.
We derive the boundedness-from-below and perturbative unitarity conditions,
and investigate the global nature of the desired electroweak vacuum.
We further impose the most recent constraints from electroweak precision observables,
collider searches, Higgs measurements and dark matter relic abundance
and direct detection experiments.
Recent phenomenological analyses of a similar $\mathbb{Z}_2\times\mathbb{Z}_2$
model without CP violation in the dark sector provide further context
for these constraints \cite{Boto:2024tzp}.
Given the large number of independent parameters and the complexity
of the resulting allowed parameter space, we employ machine-learning-assisted
sampling based on evolutionary strategies.
This allows us not only to explore viable regions without
imposing simplifying assumptions on the scalar potential,
but also to identify parameter configurations that maximize
the CP-violating form factors while satisfying all theoretical
and experimental constraints.

The remainder of this paper is organized as follows. In
Section~\ref{sec:models}, we introduce the model and discuss its
scalar potential, emphasizing the generality of the parameter
space considered. We also define the special cases previously
considered in the literature.
In Section~\ref{sec: pc and pb}, we describe
the particle content and derive the relations between the
parameters in the physical and symmetry bases.
Section~\ref{sec:bfb}
is devoted to the boundedness-from-below conditions (BFB)
and the identification of the global minimum,
while the perturbative unitarity constraints and the
electroweak precision observables are discussed in Section~\ref{sec:stu}.
In
Section~\ref{sec:exp const}, we present the experimental
constraints imposed on the model.
Section~\ref{sec:visible cpv} is dedicated to the study of CP violation
in the dark sector and its manifestation in the visible sector through the
loop-induced $ZZZ$ and $ZW^+W^-$ vertices.
In Section~\ref{sec:sampling}, we describe the machine-learning
and evolutionary-strategy techniques employed to explore the
viable parameter space.
Our results for the CP-violating form
factors are presented and discussed in Section~\ref{sec:results}.
Finally,
we present our conclusions in Section~\ref{sec:conclusion}.
The appendices contain technical details of the
calculations.

\section{Model}\label{sec:models}

Our goal is to analyze an extension to the SM, with three doublets, in which two of them do not acquire a Vacuum Expectation Value (vev) after Spontaneous Symmetry Breaking (SSB), under the following $\mathbb{Z}_2 \times \mathbb{Z}_2$ symmetry.
\begin{equation}
    \mathbb{Z}_2 : \;\;\;\; \Phi_1 \rightarrow -\Phi_1, \;\;\;\; \Phi_2 \rightarrow - \Phi_2, \;\;\;\; \Phi_3 \rightarrow \Phi_3,
\end{equation}
and
\begin{equation}
    \mathbb{Z}_2 : \;\;\;\; \Phi_1 \rightarrow\Phi_1, \;\;\;\; \Phi_2 \rightarrow - \Phi_2, \;\;\;\; \Phi_3 \rightarrow \Phi_3,
\end{equation}
softly broken by a $m_{12}^2$ term.
We may write the scalar potential as  \cite{Boto:2024jgj}
\begin{align} \label{Vz2z2}
V &= V_0+V_{\mathbb{Z}_2 \times \mathbb{Z}_2},
\end{align}
where
\begin{align}
\label{V0}
V_0 &= 
m_{11}^2(\Phi_1^\dagger \Phi_1)
+m_{22}^2(\Phi_2^\dagger \Phi_2)
+m_{33}^2(\Phi_3^\dagger \Phi_3) +\nonumber\\
&\quad
+ \lambda_{1}(\Phi_1^\dagger \Phi_1)^2
+ \lambda_{2}(\Phi_2^\dagger \Phi_2)^2
+ \lambda_{3}(\Phi_3^\dagger \Phi_3)^2 +\nonumber\\
&\quad
+ \lambda_{4}(\Phi_1^\dagger \Phi_1)(\Phi_2^\dagger \Phi_2)
+ \lambda_{5}(\Phi_1^\dagger \Phi_1)(\Phi_3^\dagger \Phi_3)
+ \lambda_{6}(\Phi_2^\dagger \Phi_2)(\Phi_3^\dagger \Phi_3)+ \nonumber\\
&\quad
+ \lambda_{7}(\Phi_1^\dagger \Phi_2)(\Phi_2^\dagger \Phi_1)
+ \lambda_{8}(\Phi_1^\dagger \Phi_3)(\Phi_3^\dagger \Phi_1)
+ \lambda_{9}(\Phi_2^\dagger \Phi_3)(\Phi_3^\dagger \Phi_2), \\[6pt]
\label{V_z2z2}
V_{\mathbb{Z}_2 \times \mathbb{Z}_2} &= 
-m_{12}^2 (\Phi_1^\dagger \Phi_2)
+ \lambda_{10}(\Phi_1^\dagger \Phi_2)^2
+ \lambda_{11}(\Phi_1^\dagger \Phi_3)^2
+ \lambda_{12}(\Phi_2^\dagger \Phi_3)^2
+ \text{h.c. .}
\end{align}
 In Eq.~\eqref{V_z2z2}, the terms
$m_{12}^2,\lambda_{10},\lambda_{11},\lambda_{12}$ can be complex and
we will assume that from now on. This assumption leads to a symmetry-allowed mixing between the neutral states. We will follow a notation close to
Ref.~\cite{Boto:2024jgj}, separating the real and imaginary
parts, that is
\begin{align}
  \label{eq:3}
  m_{12}^2=&\text{Re}(m_{12}^2) + i\, \text{Im}(m_{12}^2),\quad
  \lambda_{10}=\text{Re}(\lambda_{10}) + i\,
  \text{Im}(\lambda_{10})\\
  \lambda_{11}=&\text{Re}(\lambda_{11}) + i\,\text{Im}(\lambda_{11}),
  \quad
  \lambda_{12}=\text{Re}(\lambda_{12}) + i\, \text{Im}(\lambda_{12})\nonumber .
\end{align}
The model considered here has previously been studied under
additional restrictions on the scalar potential. In particular,
the so-called dark democracy limit, in our notation, corresponds
to imposing
\begin{equation}
    m_{11}^2 = m_{22}^2, \qquad
    \lambda_5 = \lambda_6, \qquad
    \lambda_8 = \lambda_9, \qquad
    \lambda_{11} = \lambda_{12}^*,
\end{equation}
thereby relating the parameters governing the masses of the two
inert doublets and their interactions with the active doublet.
A less restrictive scenario, referred to as the dark hierarchy
limit, was subsequently considered in
Ref.~\cite{Cordero-Cid:2020yba}, where these relations are
generalised to
\begin{equation}
    m_{11}^2 = n\, m_{22}^2, \qquad
    \lambda_5 = n\, \lambda_6, \qquad
    \lambda_8 = n\, \lambda_9, \qquad
    \lambda_{11} = n\, \lambda_{12}^*,
\end{equation}
with $0 \leq n \leq 1$, such that the dark democracy limit
is recovered for $n=1$. In the present work, we do not impose
either of these restrictions, allowing the corresponding
parameters of the scalar potential to vary independently.
This is only possible due to the AI optimized scans that we have
performed.

\section{\label{sec: pc and pb}Particle Content and the Physical Basis}

We consider the vacuum where only $\Phi_3$ develops a vev. After SSB, we can parametrize the doublets in the symmetry basis as:
\begin{equation}\label{vacuum_DM}
    \Phi_1 = 
    \begin{pmatrix}
    w_1^+ \\
    \frac{y_1 + i z_1}{\sqrt{2}} 
    \end{pmatrix}, 
    \;\;\;\;
    \Phi_2  = 
    \begin{pmatrix}
    w_2^+ \\
    \frac{y_2 + i z_2}{\sqrt{2}}
    \end{pmatrix}, 
    \;\;\;\;
    \Phi_3  = 
    \begin{pmatrix}
    G^+ \\
    \frac{v + h + i G^0}{\sqrt{2}}
    \end{pmatrix}.
\end{equation}
Since the symmetry is softly broken by the $m_{12}^2$ term, the states of $\Phi_1$ and $\Phi_2$ mix \footnote{Any additional terms that may break the symmetry softly, i.e. $m_{13}^2$ and $m_{23}^2$, are forbidden by the minimization conditions, for the chosen vacuum. The $m_{12}^2$ term induces mixing between the two inert doublets, allowing CP violation to manifest itself in their mass spectrum and gauge interactions, and consequently in the one-loop form factors considered in this work.}. Moreover, $G^0$ and $G^+$ are the would-be Goldstone bosons, which, in the unitary gauge, become the
longitudinal components of the $Z^0$ and $W^+$ gauge bosons, respectively.

From the minimization equations at the desired vacuum, we obtain
\begin{equation}\label{m33_eq}
    m_{33}^2 = - \lambda_3 v^2 , \;\;\; v^2 = - \frac{m_{33}^2}{\lambda_3},
\end{equation}
requiring $m_{33}^2 < 0$ and $\lambda_3 > 0$ (will be needed for Boundedness From Below). These parameters are completely defined by the Higgs mass $m_h^2 = 2 \lambda_3 v^2=(125\;\text{GeV})^2$ and by the vev, $v = 246\;\text{GeV}$. Without loss of generality, we shall consider $h_1$ to be the DM candidate. 

In the basis $\{w_1^+,w_2^+\}$, the charged scalar mass matrix reads
\begin{equation}
  \label{eq:5}
  M^2_{\rm ch}= \frac{\partial^2V}{\partial w_i^- \partial w_j^+} =
  \begin{bmatrix}
    \frac{1}{2}\lambda_5 v^2 +m_{11}^2 & -\text{Re}(m_{12}^2)-i\,
    \text{Im}(m_{12}^2)  \\*[1mm]
    -\text{Re}(m_{12}^2)+i \text{Im}(m_{12}^2) &
    \frac{1}{2}\lambda_6 v^2+m_{22}^2 \ 
  \end{bmatrix}.
\end{equation}
This is a hermitian matrix and should be diagonalized by a unitary
matrix. Although a general unitary matrix needs four parameters, three
phases and one angle, for this matrix this is
redundant (\textit{c.f.} discussion in appendix~\ref{appendix-redundancy}),
and we can define
\begin{equation}
  \label{eq:6}
  Q=
  \begin{bmatrix}
    c_\alpha & -s_\alpha e^{i\, \phi}\\
    s_\alpha e^{-i\, \phi}& c_\alpha
  \end{bmatrix}, \quad
  Q M^2_{\rm ch} Q^\dagger = \text{diag}(m^2_{H_1^\pm},m^2_{H_2^\pm})\equiv
  D^2_{\rm ch} \, ,
\end{equation}
where $c_\alpha=\cos(\alpha),s_\alpha=\sin(\alpha)$. Notice that we
have,
\begin{equation}
  \label{eq:1}
  \begin{bmatrix}
    w_1^+\\
    w_2^+
  \end{bmatrix} = Q^\dagger
  \begin{bmatrix}
    H_1^+\\
    H_2^+
  \end{bmatrix} =
  \begin{bmatrix}
    c_\alpha & s_\alpha e^{i\, \phi}\\
    -s_\alpha e^{-i\, \phi}& c_\alpha 
  \end{bmatrix}
  \begin{bmatrix}
    H_1^+\\
    H_2^+
  \end{bmatrix}\, .
\end{equation}
Now from
Eq.~\eqref{eq:6} we get
\begin{align}
  \label{eq:7}
  &M^2_{\rm ch}= Q^\dagger D^2_{\rm ch}  Q
\nonumber\\*[1mm]
  &=  \begin{bmatrix}
    \frac{1}{2} (m_{H_1^\pm}^2 + m_{H_2^\pm}^2 + (m_{H_1^\pm}^2-m_{H_2^\pm}^2)
    c_{2\alpha} )  &
    -  \frac{1}{2}  (m_{H_1^\pm}^2-m_{H_2^\pm}^2)
    s_{2\alpha} (c_{\phi} + i\, s_{\phi})\\[+2mm]
 -   \frac{1}{2}(m_{H_1^\pm}^2-m_{H_2^\pm}^2)
    s_{2\alpha} (c_{\phi} - i\, s_{\phi})
    &
 \frac{1}{2} (m_{H_1^\pm}^2 + m_{H_2^\pm}^2 - (m_{H_1^\pm}^2-m_{H_2^\pm}^2)
    c_{2\alpha} )
  \end{bmatrix}.
\end{align}
Comparing Eq.~(\ref{eq:5}) with Eq.~(\ref{eq:7}) we obtain the
relations,
\allowdisplaybreaks
\begin{align}
  m_{11}^2=&\frac{1}{2} \left(m_{H_1^\pm}^2 + m_{H_2^\pm}^2 -\lambda_5 v^2
  + (m_{H_1^\pm}^2-m_{H_2^\pm}^2)  c_{2\alpha} \right)  \label{eq:8a},\\*[1mm]
  m_{22}^2=&\frac{1}{2} \left(m_{H_1^\pm}^2 + m_{H_2^\pm}^2 -\lambda_6 v^2
    - (m_{H_1^\pm}^2-m_{H_2^\pm}^2)  c_{2\alpha} \right)  \label{eq:8b},\\*[1mm]
  \text{Re}(m_{12}^2)=& (m_{H_1^\pm}^2-m_{H_2^\pm}^2) c_\alpha
  s_\alpha c_{\phi}
    \label{eq:8c},\\*[1mm]
  \text{Im}(m_{12}^2)=&(m_{H_1^\pm}^2-m_{H_2^\pm}^2) c_\alpha
  s_\alpha s_{\phi}   \label{eq:8d}.
\end{align}
As discussed below, the angle $\phi$ is not an independent
parameter.

The situation is more complicated for the neutral scalars because
there are no definite CP eigenstates. The four states mix. We will follow
closely the approach of Ref.~\cite{Boto:2024jgj}.
In the basis, $\{y_1,y_2,z_1,z_2\}$ the mass matrix for the neutral
scalars reads
\begin{equation}
  \label{eq:9}
  M^2_{n}=
  \begin{bmatrix}
    A & B\\
    B^T & C
  \end{bmatrix},
\end{equation}
where the matrices $A,B,C$ are
\begin{align}
  \label{eq:10}
  A=&
  \begin{bmatrix}
    m_{11}^2 + \frac{1}{2} \left(\lambda_5 + \lambda_8 + 2
      \text{Re}(\lambda_{11})\right) v^2 &
    -\text{Re}(m_{12}^2) \\*[1mm]
    -\text{Re}(m_{12}^2) &
    m_{22}^2 + \frac{1}{2} \left(\lambda_6 + \lambda_9 + 2
      \text{Re}(\lambda_{12})\right) v^2 
  \end{bmatrix},\\[+2mm]
  B=&
  \begin{bmatrix}
    \text{Im}(\lambda_{11}) v^2 & \text{Im}(m_{12}^2)\\*[1mm]
    -\text{Im}(m_{12}^2) &\text{Im}(\lambda_{12}) v^2
  \end{bmatrix},\\[+2mm]
  C=&
  \begin{bmatrix}
    m_{11}^2 + \frac{1}{2} \left(\lambda_5 + \lambda_8 - 2
      \text{Re}(\lambda_{11})\right) v^2 & 
    -\text{Re}(m_{12}^2) \\*[1mm]
    -\text{Re}(m_{12}^2) &m_{22}^2 + \frac{1}{2} \left(\lambda_6 + \lambda_9 - 2
    \text{Re}(\lambda_{12})\right) v^2 
  \end{bmatrix}.
\end{align}
To find the states in the physical basis, we perform a rotation with
an orthogonal matrix $R_\gamma$, given by
\begin{equation}
  \label{eq:11}
  R_\gamma = 
  \begin{bmatrix}
    R_{11}&R_{12}&R_{13}&R_{14}\\
    R_{21}&R_{22}&R_{23}&R_{24}\\
    R_{31}&R_{32}&R_{33}&R_{34}\\
    R_{41}&R_{42}&R_{43}&R_{44}
  \end{bmatrix}
\end{equation}
This orthogonal matrix can be parameterized by six angles,
\begin{align}
  \label{eq:12}
  R_{11}=& c_{\gamma_1} c_{\gamma_2} c_{\gamma_3},
  \\
  R_{12}=&-c_{\gamma_2} c_{\gamma_3} s_{\gamma_1},\\
  R_{13} =& -c_{\gamma_3} s_{\gamma_2},\\
  R_{14} =& -s_{\gamma_3},\\
  R_{21} =& 
   c_{\gamma_1} (-c_{\gamma_5} s_{\gamma_2} s_{\gamma_4} -
   c_{\gamma_2} s_{\gamma_3} s_{\gamma_5}) +  
    c_{\gamma_4} c_{\gamma_5} s_{\gamma_1},\\
  R_{22} =& 
   c_{\gamma_1} c_{\gamma_4} c_{\gamma_5} - 
    s_{\gamma_1} (-c_{\gamma_5} s_{\gamma_2} s_{\gamma_4} -
    c_{\gamma_2} s_{\gamma_3} s_{\gamma_5}),\\ 
  R_{23} =& -c_{\gamma_2} c_{\gamma_5} s_{\gamma_4} + s_{\gamma_2}
  s_{\gamma_3} s_{\gamma_5},\\ 
  R_{24} =& -c_{\gamma_3} s_{\gamma_5},\\
  R_{31} =& s_{\gamma_1} (c_{\gamma_6} s_{\gamma_4} - c_{\gamma_4}
  s_{\gamma_5} s_{\gamma_6}) +  
    c_{\gamma_1} (-c_{\gamma_2} c_{\gamma_5} s_{\gamma_3} s_{\gamma_6} + 
       s_{\gamma_2} (c_{\gamma_4} c_{\gamma_6} + s_{\gamma_4}
       s_{\gamma_5} s_{\gamma_6})),\\ 
  R_{32} =& c_{\gamma_1} (c_{\gamma_6} s_{\gamma_4} - c_{\gamma_4}
  s_{\gamma_5} s_{\gamma_6}) -  
    s_{\gamma_1} (-c_{\gamma_2} c_{\gamma_5} s_{\gamma_3} s_{\gamma_6} + 
       s_{\gamma_2} (c_{\gamma_4} c_{\gamma_6} + s_{\gamma_4}
       s_{\gamma_5} s_{\gamma_6})),\\ 
  R_{33} =& c_{\gamma_5} s_{\gamma_2} s_{\gamma_3} s_{\gamma_6} + 
    c_{\gamma_2} (c_{\gamma_4} c_{\gamma_6} + s_{\gamma_4} s_{\gamma_5} s_{\gamma_6}),\\
  R_{34} =& -c_{\gamma_3} c_{\gamma_5} s_{\gamma_6},\\
  R_{41} =& s_{\gamma_1} (c_{\gamma_4} c_{\gamma_6} s_{\gamma_5} +
  s_{\gamma_4} s_{\gamma_6}) +  
    c_{\gamma_1} (c_{\gamma_2} c_{\gamma_5} c_{\gamma_6} s_{\gamma_3} + 
       s_{\gamma_2} (-c_{\gamma_6} s_{\gamma_4} s_{\gamma_5} +
       c_{\gamma_4} s_{\gamma_6})),\\ 
  R_{42} =& c_{\gamma_1} (c_{\gamma_4} c_{\gamma_6} s_{\gamma_5} +
  s_{\gamma_4} s_{\gamma_6}) -  
    s_{\gamma_1} (c_{\gamma_2} c_{\gamma_5} c_{\gamma_6} s_{\gamma_3} + 
       s_{\gamma_2} (-c_{\gamma_6} s_{\gamma_4} s_{\gamma_5} +
       c_{\gamma_4} s_{\gamma_6})),\\ 
  R_{43} =& -c_{\gamma_5} c_{\gamma_6} s_{\gamma_2} s_{\gamma_3} + 
    c_{\gamma_2} (-c_{\gamma_6} s_{\gamma_4} s_{\gamma_5} + c_{\gamma_4} s_{\gamma_6}),\\
  R_{44} =& c_{\gamma_3} c_{\gamma_5} c_{\gamma_6}\, .
\end{align}

Now we use the same method as before. We should have
\begin{equation}
  \label{eq:13}
   M^2_{n}= R_{\gamma}^T D^2_{n} R_{\gamma},\quad D^2_{n} =
   \text{diag}(m^2_{h_1},m^2_{h_2} ,m^2_{h_3} ,m^2_{h_4}),
\end{equation}
or
\begin{equation}
  \label{eq:14}
  \left(M^2_{n}\right)_{ij}= \sum_k R_{ k i}\  m^2_{h_{k}}\
  R_{ k j} \equiv S_{ij},
\end{equation}
where, for simplicity, we drop the subscript $\gamma$ and we use the symbol
$S$ for the sum on the right-hand side of Eq.~(\ref{eq:14}). We see that the
parameters that appear in the matrix $B$ do not appear on $A$ and
$C$. Therefore one can solve for the parameters in the blocks $A,C$. We get
\begin{align}
  \label{eq:15}
  \lambda_8 =& (-2 m_{11}^2 + S_{11} + S_{33} - \lambda_5 v^2)/v^2,\\
  \lambda_9 =& (-2 m_{22}^2 + S_{22} + 
  S_{44} - \lambda_6 v^2)/v^2,\\
  \text{Re}(\lambda_{11}) =& (S_{11} - S_{33})/(2 v^2),\\
  \text{Re}(\lambda_{12}) =& (  S_{22} - S_{44})/(2 v^2).
\end{align}
In fact, we did not solve for all the parameters in blocks $A$ and
$C$.
Indeed, the quantity $\text{Re}(m_{12}^2)$ also appears in those
blocks, but it has already been determined from the charged scalar sector in
Eq.~(\ref{eq:8c}).
However, there is a
potential problem, because one must have at the same time,
\begin{equation}
  \label{eq:8}
  \text{Re}(m_{12}^2) =-S_{12}, \quad \text{Re}(m_{12}^2)= -S_{34}.
\end{equation}
For this to hold, one must have,
\begin{equation}
  \label{eq:16}
  S_{12} - S_{34}=0
\end{equation}
implying a relation among the masses; not all of them can be taken as
independent. Looking at block $B$ one obtains
\begin{align}
  \label{eq:17}
   \text{Im}(\lambda_{11}) =& S_{13}/v^2,\\
   \text{Im}(\lambda_{12}) =& S_{24}/v^2 ,  
 \end{align}
 but we have a similar problem for $\text{Im}(m_{12}^2)$ which had
 already been obtained in Eq.~(\ref{eq:8d}). For consistency, one
 should have
 \begin{equation}
   \label{eq:18}
   \text{Im}(m_{12}^2) =S_{14}, \quad \text{Im}(m_{12}^2)=- S_{23} .
 \end{equation}
 Therefore we obtain another relation among the masses,
 \begin{equation}
   \label{eq:19}
   S_{14}+S_{23}=0 \, .
 \end{equation}
Using the definition of $S_{ij}$ we can write explicitly,
\begin{eqnarray}
X_{1k} &=&
R_{k1} R_{k2} -R_{k3} R_{k4}\ \ \  \textrm{(no sum)}\, , \label{eq:20a}
\\
X_{2k} &=&
R_{k1} R_{k4} +R_{k2} R_{k3} \ \ \  \textrm{(no sum)}\, .
\label{eq:20b}
\end{eqnarray}
Eqs.~\eqref{eq:20a}-\eqref{eq:20b} define the quantities 
$X_{1k}$ and $X_{2k}$ \cite{Boto:2024jgj}.
Then,
\be
\sum_{k=1}^{4} X_{1k}\, m_{h_k}^2 = 0\, ,
\ \ \ \sum_{k=1}^{4} X_{2k}\, m_{h_k}^2 = 0\, .
\ee
These equations give two relations among the
neutral squared masses. They are linear equations on these and can be
used to obtain two of the masses as functions of the angles and the
other two masses.
We take as independent parameters $m_{h_1},m_{h_2}$,
and express the remaining masses in terms of them:~\footnote{Henceforth,
the inversion formulae apply to the generic, non-degenerate case;
singular cases, such as $X_{14} X_{23} - X_{13} X_{24}=0$ must be treated separately.}
\begin{align}
\label{eq:21}
m_{h_3}^2 =& -  \frac{
m_{h_1}^2 X_{14} X_{21} + m_{h_2}^2 X_{14} X_{22} - m_{h_1}^2 X_{11} X_{24} -
m_{h_2}^2 X_{12} X_{24}}{ 
X_{14} X_{23} - X_{13} X_{24}},\\[+2mm]
m_{h_4}^2 =& - \frac{-m_{h_1}^2 X_{13} X_{21} - m_{h_2}^2 X_{13} X_{22} + 
m_{h_1}^2 X_{11} X_{23} + m_{h_2}^2 X_{12} X_{23}}{X_{14} X_{23} - X_{13} X_{24}}.
\end{align}
We note that the fact that the masses are not all independent is not
new. This has been found in the
C2HDM \cite{Fontes:2014xva,Fontes:2017zfn} where we have three masses
with one relation, obtaining one mass as a function of the other two, and also in the
C3HDM \cite{Boto:2024jgj,Boto:2025ovp,deSouza:2025bpl} where we have
five masses with
three relations, implying that three masses are obtained from
two independent ones. 

There is one final question we need to address. For $
\text{Re}(m_{12}^2)$ and $\text{Im}(m_{12}^2)$ we have two
definitions,
\begin{align}
\label{eq:22}
\text{Re}(m_{12}^2)=& (m_{H_1^\pm}^2-m_{H_2^\pm}^2) c_\alpha
s_\alpha c_{\phi} = -S_{12}
\\
\text{Im}(m_{12}^2)=&(m_{H_1^\pm}^2-m_{H_2^\pm}^2) c_\alpha
s_\alpha s_{\phi}  = S_{14} \, .
\end{align}
This means that the angle $\phi$ is not an independent parameter. We
obtain,
\begin{align}
\label{eq:23}
c_\phi=& - \frac{S_{12}}{(m_{H_1^\pm}^2-m_{H_2^\pm}^2)
 c_\alpha s_\alpha}, \quad
s_\phi=\frac{S_{14}}{(m_{H_1^\pm}^2-m_{H_2^\pm}^2)
 c_\alpha s_\alpha} \, ,
\end{align}
where the $S_{ij}$ are given in Eq.~(\ref{eq:14}). Also one must check
that $|c_\phi|,|s_\phi| \leq 1$ and $c_\phi^2+s_\phi^2=1$.
Thus,
there must be another relation among the masses to fulfill these conditions.
It is sufficient to require,
\begin{equation}
\label{eq:26}
1 = c_\phi^2+s_\phi^2=
\frac{S_{12}^2+S_{14}^2}{(m_{H_1^\pm}^2-m_{H_2^\pm}^2)^2 c_\alpha^2s_\alpha^2}.
\end{equation}
But one can write,
\begin{equation}
\label{eq:27}
S_{12}=\beta_1 m_{h_1}^2 + \beta_2 m_{h_2}^2,\quad
S_{14}=\eta_1 m_{h_1}^2 + \eta_2 m_{h_2}^2,
\end{equation}
where $\beta_i,\eta_i$ can be easily obtained from Eq.~(\ref{eq:14}) and
Eq.~(\ref{eq:21}). We get,
\begin{align}
\label{eq:32}
\beta_1=&\frac{1}{X_{14} X_{23}-X_{13} X_{24}}
\left[-R_{11} R_{12} X_{13} X_{24}+R_{11} R_{12} X_{14}
X_{23}+R_{31} R_{32} X_{11} X_{24}\right.\nonumber\\
&\left. \hskip 35mm 
-R_{31} R_{32} X_{14}
X_{21}-R_{41} R_{42} X_{11} X_{23}+R_{41} R_{42} X_{13}
X_{21} \right]\, ,
\\[+2mm]
\beta_2=&\frac{1}{X_{14} X_{23}-X_{13} X_{24}}
\left[-R_{21} R_{22} X_{13} X_{24}+R_{21} R_{22} X_{14}
X_{23}+R_{31} R_{32} X_{12} X_{24}\right.\nonumber\\
&\left. \hskip 35mm 
-R_{31} R_{32} X_{14}
X_{22}-R_{41} R_{42} X_{12} X_{23}+R_{41} R_{42} X_{13}
X_{22}\right]\, ,
\\[+2mm]
\eta_1=&\frac{1}{X_{14} X_{23}-X_{13} X_{24}}
\left[ -R_{11} R_{14} X_{13} X_{24}+R_{11} R_{14} X_{14}
X_{23}+R_{31} R_{34} X_{11} X_{24}\right.\nonumber\\
&\left. \hskip 35mm 
-R_{31} R_{34} X_{14}
X_{21}-R_{41} R_{44} X_{11} X_{23}+R_{41} R_{44} X_{13}
X_{21}\right]\, ,
\\[+2mm]
\eta_2=&  \frac{1}{X_{14} X_{23}-X_{13} X_{24}}
\left[-R_{21} R_{24} X_{13} X_{24}+R_{21} R_{24} X_{14}
X_{23}+R_{31} R_{34} X_{12} X_{24}\right.\nonumber\\
&\left. \hskip 35mm 
-R_{31} R_{34} X_{14}
X_{22}-R_{41} R_{44} X_{12} X_{23}+R_{41} R_{44} X_{13}
X_{22} \right]\, .
\end{align}
Now we can transform Eq.~(\ref{eq:26}) into a
quadratic equation for $m_{h_2}^2$,
\begin{equation}
\label{eq:28}
a\, m_{h_2}^4 + b\, m_{h_2}^2 + c =0,
\end{equation}
where
\begin{equation}
\label{eq:29}
a=(\beta_2^2+\eta_2^2),\ \ \ 
b= 2 (\beta_1\beta_2+\eta_1\eta_2)m_{h_1}^2,\ \ \ 
c=(\beta_1^2+\eta_1^2)m_{h_1}^4 -(m_{H_1^\pm}^2-m_{H_2^\pm}^2)^2 c_\alpha^2s_\alpha^2.
\end{equation}
The solution is
\begin{equation}
\label{eq:30}
m_{h_2}^2= \frac{-b \pm \sqrt{\Delta}}{2 a}, \quad \Delta = b^2-4ac\, ,
\end{equation}
with the requirements that
\begin{equation}
\label{eq:31}
\Delta >0,\ \ \  m_{h_2}^2 >0,
\end{equation}
showing that only $m_{h_1}$ is independent.

In summary, fixing the (physical) mass basis, one can use the 18 free parameters,
\begin{equation}
\label{18_physical}
m_{H_1^\pm},\; m_{H_2^\pm}, \; m_{h_1}, \; \lambda_{1, 2, 4, 5, 6, 7},\; \text{Re}(\lambda_{10}),\; \text{Im}(\lambda_{10}),\; \gamma_{1, 2, 3, 4, 5, 6},\; \alpha,
\end{equation}
and one can also write the remaining parameters in terms of the physical basis: 
\allowdisplaybreaks
\begin{align}
m_h^2 =&\,  2 \lambda_3 v^2, \\[+2mm]
m_{h_2}^2 =&\,  \frac{-b \pm \sqrt{\Delta}}{2 a}, \\[+2mm]
m_{h_3}^2 =&\,  -  \frac{
m_{h_1}^2 X_{14} X_{21} + m_{h_2}^2 X_{14} X_{22} - m_{h_1}^2 X_{11} X_{24} -
m_{h_2}^2 X_{12} X_{24}}{ 
X_{14} X_{23} - X_{13} X_{24}},\\[+2mm]
m_{h_4}^2 =&\,  - \frac{-m_{h_1}^2 X_{13} X_{21} - m_{h_2}^2 X_{13} X_{22} + 
m_{h_1}^2 X_{11} X_{23} + m_{h_2}^2 X_{12} X_{23}}{X_{14} X_{23} -
X_{13} X_{24}},\\
m_{11}^2=&\, \frac{1}{2} \left(m_{H_1^\pm}^2 + m_{H_2^\pm}^2 -\lambda_5 v^2
+ (m_{H_1^\pm}^2-m_{H_2^\pm}^2)  c_{2\alpha} \right),  \\
m_{22}^2=&\, \frac{1}{2} \left(m_{H_1^\pm}^2 + m_{H_2^\pm}^2 -\lambda_6 v^2
- (m_{H_1^\pm}^2-m_{H_2^\pm}^2)  c_{2\alpha} \right),  \\
m_{33}^2 =&\,  - \lambda_3 v^2, \\
   \text{Re}(m_{12}^2)=&\,   -S_{12},
\\
\text{Im}(m_{12}^2)=&\,  S_{14} \, ,\\
c_\phi=&\,  - \frac{S_{12}}{(m_{H_1^\pm}^2-m_{H_2^\pm}^2)
 c_\alpha s_\alpha}, \\
s_\phi=&\, \frac{S_{14}}{(m_{H_1^\pm}^2-m_{H_2^\pm}^2)
 c_\alpha s_\alpha} \, ,\\
\lambda_8 =&\,  (-2 m_{11}^2 + S_{11} + S_{33} - \lambda_5 v^2)/v^2,\\
\lambda_9 =&\,  (-2 m_{22}^2 + S_{22} + 
S_{44} - \lambda_6 v^2)/v^2,\\
\text{Re}(\lambda_{11}) =&\,  (S_{11} - S_{33})/(2 v^2),\\
\text{Re}(\lambda_{12}) =&\,  (  S_{22} - S_{44})/(2 v^2),\\
\text{Im}(\lambda_{11}) =&\,  S_{13}/v^2,\\
\text{Im}(\lambda_{12}) =&\,  S_{24}/v^2 .
\end{align}
We emphasize that these relations provide the ``inversion''
expressing all relevant parameters in terms
of the 18 physical parameters in Eq.~\eqref{18_physical}.

\section{\label{sec:bfb}Boundedness From Below and Global Minimum}

We establish sufficient BFB conditions using the method described
in Refs.~\cite{Boto:2022uwv, Faro:2019vcd}, which consists in
finding a quadratic form that bounds our potential from
below.~\footnote{Recent studies have addressed the BFB conditions of the
$\mathbb{Z}_2 \times \mathbb{Z}_2$-symmetric 3HDM through different approaches.
Ref.~\cite{Jurciukonis:2026dmc} employs progressively more restrictive
sets of necessary conditions, supplemented by
numerical minimisation and machine-learning techniques,
whereas Ref.~\cite{Abu-Ajamieh:2026bat} derives an exact algorithmic criterion
based on the algebraic determination of stationary configurations
along both neutral and charge-breaking directions.
While these approaches allow for a more comprehensive exploration of
the BFB parameter space,
their most rigorous implementations can be computationally very demanding,
particularly in the context of our very large-scale parameter scans.}
Furthermore, we must ensure that the state defined in Eq.~\eqref{vacuum_DM}
is the true global minimum. To compare different minima and exclude those
that are strictly deeper than our desired vacuum, we employ the bilinear
formalism  \cite{Maniatis:2014oza}.
This approach has been applied, for instance, to the
N2HDM in Ref.~\cite{Ferreira:2019iqb}, the 2HDMS in Ref.~\cite{Lahiri:2024rya},
and to the 2HDM2S in Ref.~\cite{Boto:2025mmn}
(we provide further details in Appendix~\ref{bilinar_formalism}).
Since the existence of deeper minima cannot be excluded analytically in all cases, we additionally employ the numerical minimization routines of \texttt{CERN} library
\texttt{Minuit}~\cite{james:1975dr}  to search for competing minima and reject parameter configurations for which a deeper minimum is found.
The numerical minimization used to identify the global minimum also
provides a numerical check of the BFB conditions.

To find sufficient BFB conditions, we use the method described in Refs.~\cite{Faro:2019vcd, Boto:2022uwv}. 
We can write the quartic part of the potential as
\begin{equation}
    V_{\rm Quartic} = V_N + V_{CB} + V_{\mathbb{Z}_2 \times \mathbb{Z}_2}^{\textrm{with } m_{12}^2=0}\,,
\end{equation}
where
\begin{align}\label{Vn_bfb}
    V_N &= \lambda_1(\phi_1^\dagger \phi_1)^2 + \lambda_2(\phi_2^\dagger \phi_2)^2 + \lambda_3(\phi_3^\dagger \phi_3)^2 + (\lambda_4 + \lambda_7)(\phi_1^\dagger \phi_1)(\phi_2^\dagger \phi_2) \nonumber \\
    &\quad + (\lambda_5 + \lambda_8)(\phi_1^\dagger \phi_1)(\phi_3^\dagger \phi_3) + (\lambda_6 + \lambda_9)(\phi_2^\dagger \phi_2)(\phi_3^\dagger \phi_3) ,
\end{align}
and
\begin{equation}\label{Vcb_bfb}
    V_{CB} = -\lambda_7 z_{12} - \lambda_8 z_{13} - \lambda_9 z_{23},
\end{equation}
with
\begin{equation}
    z_{ij} = (\phi_i^\dagger \phi_i)(\phi_j^\dagger \phi_j) - (\phi_i^\dagger \phi_j)(\phi_j^\dagger \phi_i) \quad (\text{no sum}).
\end{equation}
Using the following parameterization for the doublets,
\begin{equation}
    \phi_1 = \sqrt{r_1} \begin{pmatrix} 0 \\ 1 \end{pmatrix}, \quad 
    \phi_2 = \sqrt{r_2} \begin{pmatrix} \sin(\alpha_2) \\ \cos(\alpha_2)e^{i\beta_2} \end{pmatrix}, \quad 
    \phi_3 = \sqrt{r_3} e^{i\gamma} \begin{pmatrix} \sin(\alpha_3) \\ \cos(\alpha_3)e^{i\beta_3} \end{pmatrix},
\end{equation}
we can construct a quadratic form that bounds the potential from below. Following Ref.~\cite{Boto:2022uwv}, sufficient conditions for the potential to be BFB are equivalent to requiring that the quadratic form
\begin{equation}\label{quadratic_form}
  \frac{1}{2} \sum_{i,j} r_i A_{ij} r_j, \quad \text{where} \quad
  A = \begin{bmatrix}
    A_{11} & A_{12} & A_{13} \\
    A_{12} & A_{22} & A_{23} \\
    A_{13} & A_{23} & A_{33}
  \end{bmatrix},
\end{equation}
is copositive. The elements of the symmetric matrix $A$ are given by:
\begin{align}
    A_{11} &= 2 \lambda_1, \nonumber \\
    A_{12} &= \lambda_4 + \lambda_7 + \min(0,-\lambda_7) - 2|\lambda_{10}|, \nonumber \\
    A_{13} &= \lambda_5 + \lambda_8 + \min(0,-\lambda_8) - 2|\lambda_{11}|, \\
    A_{22} &= 2 \lambda_2, \nonumber \\
    A_{23} &= \lambda_6 + \lambda_9 + \min(0,-\lambda_9) - 2|\lambda_{12}|, \nonumber \\
    A_{33} &= 2 \lambda_3. \nonumber
\end{align}
This means that the following copositivity conditions must be satisfied:
\begin{align}
  \label{eq:coposi}
  & A_{11} \ge 0, \quad A_{22} \ge 0, \quad A_{33} \ge 0\, ,\nonumber\\[+2mm]
  &\overline{A}_{12} \equiv \sqrt{A_{11}A_{22}} + A_{12} \ge 0,\quad
  \overline{A}_{13} \equiv \sqrt{A_{11}A_{33}} + A_{13} \ge 0,\quad
  \overline{A}_{23} \equiv \sqrt{A_{22}A_{33}} + A_{23} \ge 0\, ,\nonumber\\[+2mm]
  &\sqrt{A_{11}A_{22}A_{33}} + A_{12}\sqrt{A_{33}} + A_{13}\sqrt{A_{22}} + A_{23}\sqrt{A_{11}} + \sqrt{2 \overline{A}_{12}\overline{A}_{13}\overline{A}_{23}} \ge 0 .
\end{align}

We emphasize that these conditions are sufficient but not necessary
for BFB and may therefore exclude otherwise viable regions of the
parameter space.

\section{\label{sec:stu}Perturbative Unitarity and the Precision Observables S, T and U}

To derive the unitarity bounds for this model, we follow Ref.~\cite{Lopes:2025krb}, requiring that all eigenvalues $\Lambda_i$
of the scattering matrices satisfy
\begin{equation}
    |\Lambda_i| \leq 8\pi.
\end{equation}
For scattering matrices containing complex entries, we employ the method of the minors described in Ref.~\cite{Bento:2022vsb} to impose the perturbative unitarity constraints. The relevant scattering matrices are in Appendix~\ref{pert_uni}.

Regarding the precision observables, we shall follow the set up of Ref.~\cite{Grimus:2008nb} and use their expressions for the parameters. To this end, we must define the matrices $U_{3\times3}$ and $V_{3\times6}$ and a basis. We order charged physical fields as $(G^\pm, H_1^\pm, H_2^\pm)$, and the neutral fields as $(G_0,h,h_1,h_2,h_3,h_4)$, and define
\begin{equation}
    \begin{pmatrix}
    \varphi_1^0\\
    \varphi_2^0\\
    \varphi_3^0
  \end{pmatrix}
  =
  \begin{pmatrix}
    y_1 + i z_1\\
    y_2 + i z_2\\
    h + iG_0
  \end{pmatrix}.
\end{equation}
With these definitions, the relevant matrices are defined as
\begin{equation}
 U = \begin{pmatrix} 
0 & c_\alpha & s_\alpha e^{i\, \phi} \\ 
0 & -s_\alpha e^{-i\, \phi}& c_\alpha\\
1 & 0 & 0 \\ 
\end{pmatrix},
\end{equation}
and
\begin{equation}
    V= \begin{pmatrix} 
0 & 0 & R_{11} + iR_{13} & R_{21} + iR_{23} & R_{31} + iR_{33} & R_{41} + iR_{43} \\ 
0 & 0 & R_{12} + iR_{14} & R_{22} + iR_{24} & R_{32} + iR_{34} & R_{42} + iR_{44} \\ 
i & 1 & 0 & 0 & 0 & 0 
\end{pmatrix}.
\end{equation}

The matrices required for the calculation of the precision observables are $U^{\dagger}U = \mathbb{I}_{3 \times 3}$, $U^{\dagger}V$ and $V^{\dagger}V$.

\section{\label{sec:exp const}Experimental Constraints}

Having discussed the theoretical constraints, the experimental bounds follow. The electroweak precision observables described in Section~\ref{sec:stu} must be compared with the global electroweak fit in~\cite{Baak:2014ora};
we require the signal strengths of the 125 GeV Higgs boson, derived from the relevant production cross sections and branching ratios, to be consistent with the most recent ATLAS measurements within $2\sigma$  \cite{ATLAS:2022vkf}; we take into account LHC searches for new particles using the \texttt{HiggsTools-1.1.3}~\cite{Bahl:2022igd} software, with the most recent experimental data from
ATLAS and CMS; the updated $95\%$ C.L. upper limit on the
Higgs invisible branching ratio,
$\text{BR}(h\rightarrow \text{inv}) \leq 0.107$~\cite{ATLAS:2023tkt}.

The existence of new scalars can modify the behavior of Standard Model particles by opening unobserved decay modes and altering total decay widths. To ensure that the electroweak gauge bosons ($W^\pm$ and $Z$) cannot decay into these new states, we impose the following kinematic thresholds:
\begin{equation}
    m_{h_i} + m_{H_j^\pm} \geq m_W, \qquad 
    m_{h_i} + m_{h_k} \geq m_Z, \qquad 
    2 m_{H_j^\pm} \geq m_Z,
\end{equation}
where $i, k \in \{1, 2, 3, 4\}$ (with $i \neq k$) span the four neutral scalar states, and $j \in \{1, 2\}$ labels the two charged Higgs pairs. Additionally, bounds from LEP 2 searches for supersymmetry can be adapted into our framework, to prevent visible di-jet or di-lepton signals. This allows us to rule out parameter space regions where the masses of any pair of neutral scalars simultaneously satisfy the following relations  \cite{Hernandez-Sanchez:2022dnn}:
\begin{equation}
    m_{h_i} \leq 100\text{ GeV}, \qquad 
    m_{h_k} \leq 80\text{ GeV}, \qquad 
    \Delta m = |m_{h_i} - m_{h_k}| \geq 8\text{ GeV}.
\end{equation}
We implemented the model into \texttt{FeynMaster-2.1}~\cite{Fontes:2019wqh, Fontes:2021iue, Fontes:2025svw}, which combines the public programs \texttt{FeynRules-2.3.49}~\cite{Christensen:2008py, Alloul:2013bka}, \texttt{QGRAF 4.0.5}~\cite{Nogueira:1991ex} and \texttt{FeynCalc-10.1.0}~\cite{Mertig:1990an, Shtabovenko:2016sxi, Shtabovenko:2020gxv}.

\begin{figure}[H]
    \centering
    \begin{minipage}{0.5\textwidth}
        \centering
        \includegraphics[width=\linewidth]{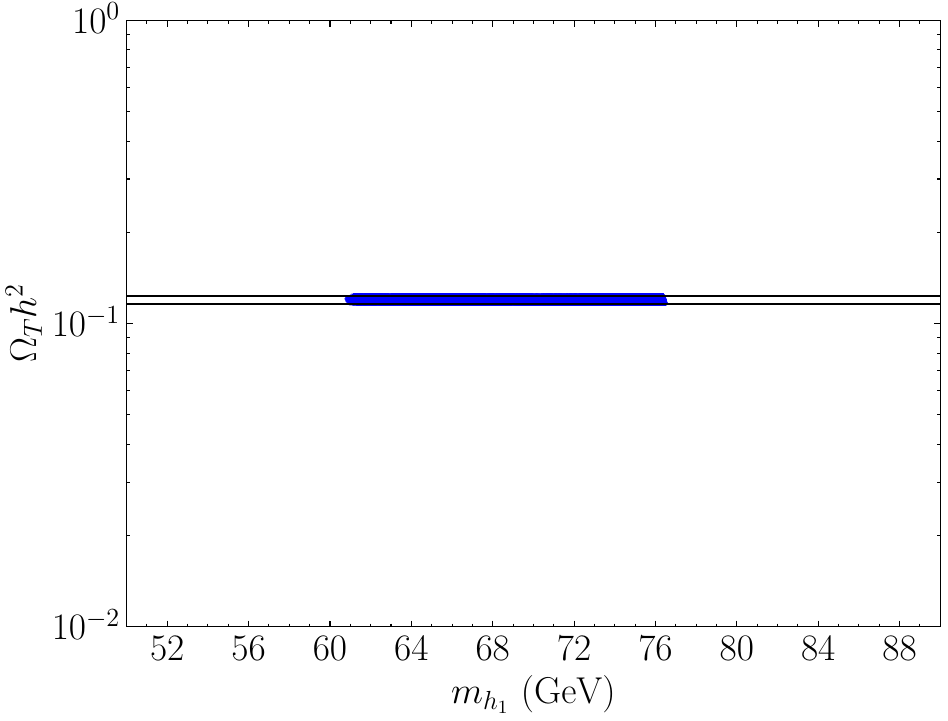}
    \end{minipage}\hfill
    \begin{minipage}{0.5\textwidth}
        \centering
        \includegraphics[width=\linewidth]{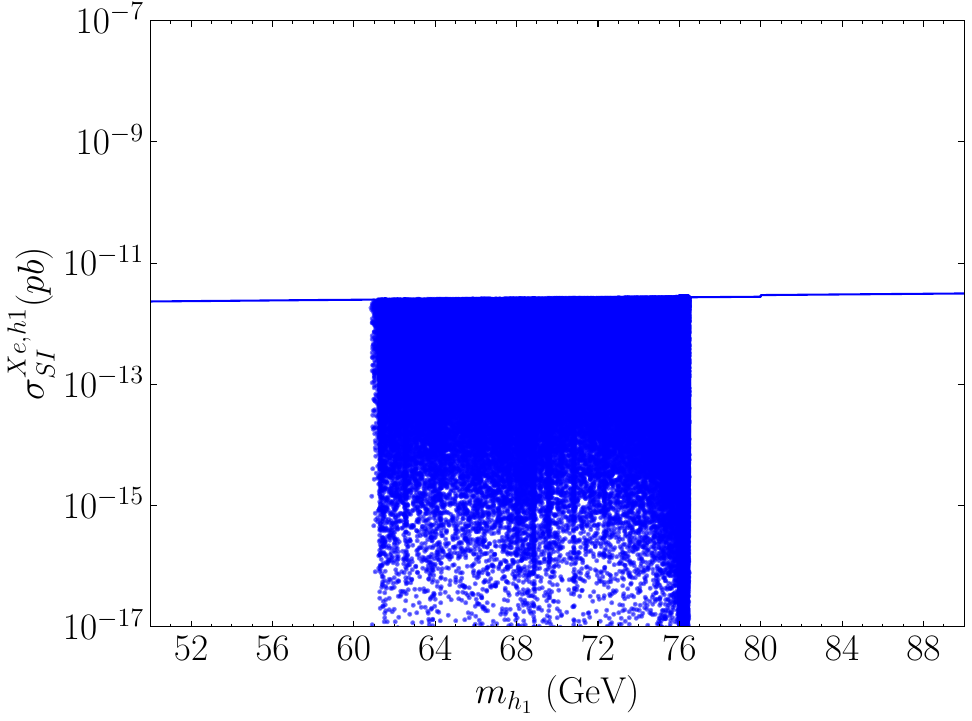}
    \end{minipage}
    \caption{DM observables as a function of the dark matter candidate mass $m_{h_1} (\mathrm{GeV})$ in the low-mass regime. The blue points 
satisfy all theoretical and experimental constraints considered in 
this work. (Left) Total dark matter relic abundance $\Omega_T h^2$, restricted to the $3\sigma$ interval $[0.1164,\,0.1236]$ 
around the measured Planck value~\cite{Planck:2018vyg}. (Right) Spin-independent $h_1$--nucleon scattering cross section on xenon, $\sigma_{\mathrm{SI}}^{\mathrm{Xe}, h_1}$ (in $\mathrm{pb}$), compared against the interpolated 90\% CL upper exclusion limit from the 2025 LZ analysis~\cite{LZ:2024zvo}, shown as the blue line.}
    \label{fig:DM_bounds}
\end{figure}

We have also ensured compliance with DM observations by
exporting the necessary files to run \texttt{micrOMEGAs-$7.1$}~\cite{Belanger:2026cpc},
in order to calculate the relic density, scattering amplitudes,
annihilation cross section and decay rates. 
We require the dark matter relic abundance to be consistent within
$3\sigma$ with the measurement reported by the \textit{Planck}
Collaboration~\cite{Planck:2018vyg},
$\Omega_T h^2 = 0.1200 \pm 0.0012$, as shown in Fig.~\ref{fig:DM_bounds}-left.
For direct detection, we impose the constraints obtained from the
recasting of the LZ data implemented in
\texttt{micrOMEGAs-7.1}~\cite{Belanger:2026cpc}.
We further require that the surviving points comply with the exclusion
limits reported by the LZ Collaboration in its 2025
analysis~\cite{LZ:2024zvo} by directly comparing the predicted
dark matter--nucleon scattering cross section with the corresponding
experimental upper bound, as shown in Fig.~\ref{fig:DM_bounds}-right.

\section{\label{sec:visible cpv}Turning the Dark CPV visible}

A more detailed analysis of the possibility that this model is CP-violating is in order.
The potential in Eq.~\eqref{V_z2z2} is not invariant under the standard CP transformation.
Using the notation from Ref.~\cite{Azevedo:2018fmj}:
\be
\Phi_1^{CP}(t, \vec{r}) = \Phi_1^*(t, -\vec{r})\, ,
\quad \Phi_2^{CP}(t, \vec{r}) = \Phi_2^*(t, -\vec{r})\, , 
\quad \Phi_3^{CP}(t, \vec{r}) = \Phi_3^*(t, -\vec{r})\, ,
\ee
this non-invariance arises because some parameters in the potential are complex, even though the chosen vacuum is real. However, this statement alone does not prove that the models are CP-violating. A model is explicitly CP-violating only if it is not invariant under any possible generalized CP symmetry. A pragmatic way to demonstrate CP violation without verifying every possible transformation is to examine the physical spectrum and couplings after SSB. This can be seen by expanding the kinetic terms of the inert doublets and focusing our attention on the coupling of the neutral scalars with the $Z$ boson:
\begin{equation}
    |D_\mu \Phi_1|^2 +|D_\mu \Phi_2|^2 = \dots + \frac{g}{2 \cos \theta_W} Z_\mu (z_1 \partial^\mu y_1 - y_1 \partial^\mu z_1 + z_2 \partial^\mu y_2 - y_2 \partial^\mu z_2).
\end{equation}
In the presence of CP violation, the neutral mass eigenstates need not have definite CP quantum numbers. Consequently, the vertices $Zh_i h_j$ can be simultaneously nonzero for every $i\neq j$~\footnote{Notice that no vertex of the type $Zhh_i$ is possible, due to the $\mathbb{Z}_2$ symmetry separating the visible sector from the dark sector.}. Having nonzero $Z \to h_i h_j$ for
every $i\neq j$ would be strictly forbidden in a CP-conserving limit, such as the 3HDM without complex couplings  \cite{deSouza:2025bpl}. Thus, these models have CPV in the dark sector.

Even though we cannot observe the dark scalars directly at colliders, this dark CPV can have an impact on the visible sector, by modifying the phenomenology of the SM particles.  Specifically, we can consider the loop-induced anomalous triple gauge boson vertices $ZZZ$ and $ZW^+W^-$, which have been thoroughly explored for the C2HDM in Ref.~\cite{Grzadkowski:2016lpv}. Feynman diagrams illustrating the possible one-loop contributions are shown in Figure~\ref{fig:gauge_loops}.

\subsection{\textit{ZZZ} at 1-loop}
Focusing on the $ZZZ$ interaction, by adopting the notation from Ref.~\cite{Belusca-Maito:2017iob}, we may write its vertex function as
\begin{equation}
\begin{aligned}
    i\Gamma_{\mu\alpha\beta} &= -\frac{q^2 - m_Z^2}{m_Z^2} e f_4^Z(q^2) (\eta_{\mu\alpha}p_{1,\beta} + \eta_{\mu\beta}p_{2,\alpha}) - \frac{q^2 - m_Z^2}{m_Z^2} e f_5^Z(q^2) \epsilon_{\mu\alpha\beta\rho}(p_1 - p_2)^\rho \\
    &\quad + \tilde{f}_1(q^2)(\eta_{\mu\alpha}p_{2,\beta} + \eta_{\mu\beta}p_{1,\alpha}) + \tilde{f}_2(q^2)\eta_{\alpha\beta}q_\mu \\
    &\quad + \tilde{f}_3(q^2)q_\mu p_{1,\beta} p_{2,\alpha} + \tilde{f}_4(q^2)q_\mu p_{1,\alpha} p_{2,\beta} + \tilde{f}_5(q^2)q_\mu (p_{1,\alpha}p_{1,\beta} + p_{2,\alpha}p_{2,\beta}),
\end{aligned}
\label{eq:Z_vertex}
\end{equation}
where the incoming $Z$ boson is off-shell with momentum $q=p_1+p_2$, and the outgoing $Z$ bosons are on-shell with momenta $p_1$ and $p_2$, respectively.
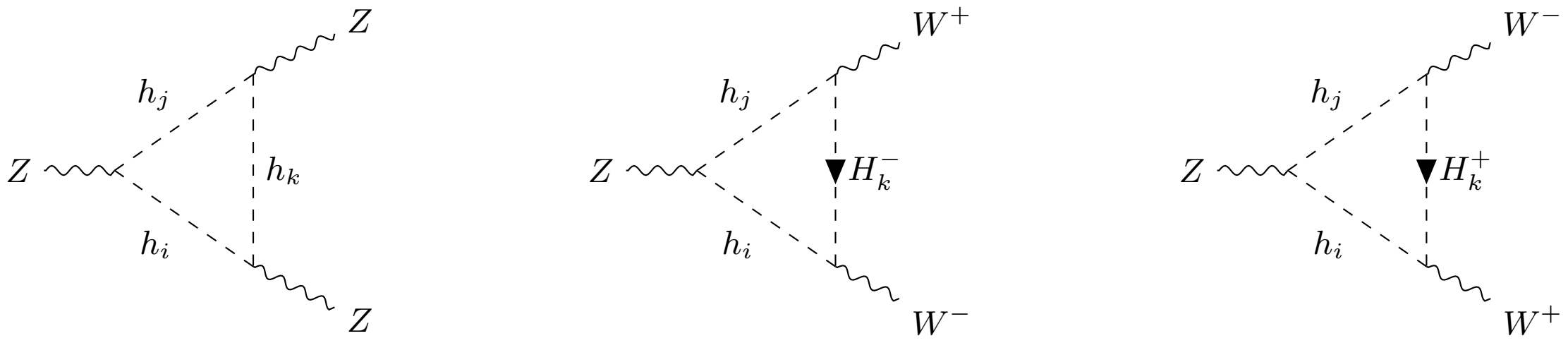
\begin{figure}[htbp]
    \centering
    % Left Diagram: ZZZ loop
    \begin{minipage}{0.32\textwidth}
        \centering
        \begin{tikzpicture}
            \begin{feynman}
                % External nodes
                \vertex (z1) at (0, 0) {$Z$};
                \vertex (z2) at (3.2, 1.4) {$Z$};
                \vertex (z3) at (3.2, -1.4) {$Z$};

                % Internal nodes
                \vertex (v1) at (0.9, 0);
                \vertex (v2) at (2.2, 0.9);
                \vertex (v3) at (2.2, -0.9);

                \diagram* {
                    (z1) -- [boson] (v1),
                    (v2) -- [boson] (z2),
                    (v3) -- [boson] (z3),

                    % Clockwise cyclic flow
                    (v1) -- [scalar, edge label=$h_j$] (v2),
                    (v2) -- [scalar, edge label=$h_k$] (v3),
                    (v3) -- [scalar, edge label=$h_i$] (v1),
                };
            \end{feynman}
        \end{tikzpicture}
    \end{minipage}\hfill
    % Center Diagram: ZWW loop with H_k^\pm
    \begin{minipage}{0.32\textwidth}
        \centering
        \begin{tikzpicture}
            \begin{feynman}
                % External nodes
                \vertex (z)  at (0, 0) {$Z$};
                \vertex (wp) at (3.2, 1.4) {$W^+$};
                \vertex (wm) at (3.2, -1.4) {$W^-$};

                % Internal nodes
                \vertex (v1) at (0.9, 0);
                \vertex (v2) at (2.2, 0.9);
                \vertex (v3) at (2.2, -0.9);

                \diagram* {
                    (z)  -- [boson] (v1),
                    (v2) -- [boson] (wp),
                    (v3) -- [boson] (wm),

                    % Right edge is H^-_k flowing downwards: 0 -> W^+ + H^-_k
                    (v1) -- [scalar, edge label=$h_j$] (v2),
                    (v2) -- [charged scalar, edge label=$H^-_k$] (v3),
                    (v3) -- [scalar, edge label=$h_i$] (v1),
                };
            \end{feynman}
        \end{tikzpicture}
    \end{minipage}\hfill
    % Right Diagram: ZWW loop with H_k^\pm
    \begin{minipage}{0.32\textwidth}
        \centering
        \begin{tikzpicture}
            \begin{feynman}
                % External nodes (W^+ and W^- swapped to keep clockwise charge flow)
                \vertex (z)  at (0, 0) {$Z$};
                \vertex (wm) at (3.2, 1.4) {$W^-$};
                \vertex (wp) at (3.2, -1.4) {$W^+$};

                % Internal nodes
                \vertex (v1) at (0.9, 0);
                \vertex (v2) at (2.2, 0.9);
                \vertex (v3) at (2.2, -0.9);

                \diagram* {
                    (z)  -- [boson] (v1),
                    (v2) -- [boson] (wm),
                    (v3) -- [boson] (wp),

                    % Right edge is H^+_k flowing downwards: 0 -> W^- + H^+_k
                    (v1) -- [scalar, edge label=$h_j$] (v2),
                    (v2) -- [charged scalar, edge label=$H^+_k$] (v3),
                    (v3) -- [scalar, edge label=$h_i$] (v1),
                };
            \end{feynman}
        \end{tikzpicture}
    \end{minipage}
    \caption{Feynman diagrams of loop-induced anomalous gauge couplings mediated by the dark sector in the C3HDM. (Left) The $ZZZ$ vertex. (Center) The $ZW^+W^-$ vertex with $H_k^\pm$ exchange. (Right) The $ZW^+W^-$ vertex with $H_k^\pm$ exchange.}
    \label{fig:gauge_loops}
\end{figure}

While the vertex function is not an observable, it can be related with observable quantities, allowing the form factors to be measured. The form factor $f_4^Z$ is in fact CP-odd\footnote{This is explicitly shown by constructing the tree-level effective Lagrangian for the $Z^3$ interaction and matching its coupling constant to the $f_4^Z$ form factor  \cite{Belusca-Maito:2017iob}.}  while $f_5^Z$ is CP-even.
Thus, measuring $f_4^Z$ probes CP violation in the dark sector.
Since four neutral scalars can run in the loop, we extract the coefficients
of $g_{\mu\alpha} p_{1\beta}$ and $g_{\mu\beta} p_{2\alpha}$
and then obtain the $ZZZ$ form factor $f_4^{ZZZ}$ from them.
That is,
\begin{equation}
i\Gamma_{\mu\alpha\beta} = c_1 g_{\mu\alpha} p_{1\beta} + c_2 g_{\mu\beta} p_{2\alpha} + \cdots
\label{eq:ZZZ_c1c2}
\end{equation}
An important cross check is that $c_1 = c_2$ because of Bose symmetry of the two final state $Z$ bosons. Once we do that we obtain
\begin{equation}
e\, f_4^{ZZZ}(q^2) = -\frac{m_Z^2}{q^2 - m_Z^2}\, c_1.
\label{eq:f4_c1}
\end{equation}
The only diagrams that contribute to this Lorentz structure are the 24 diagrams with 3 different $h_i$ in the loop (Figure~\ref{fig:gauge_loops}). To illustrate how the divergences
cancel, we will consider the diagrams with $\{h_i, h_j, h_k\} = \{h_1 \leftrightarrow h_2, h_2 \leftrightarrow h_1, h_3\}$. Using \texttt{FeynMaster}~\cite{Fontes:2019wqh, Fontes:2021iue, Fontes:2025svw} we obtain
\begin{align}
c_1(q^2) = c_2(q^2) &= -\frac{g^3}{16\pi^2 c_W^3}\, g_{Z12} g_{Z13} g_{Z23} \Big[ C_{001}(m_Z^2, q^2, m_Z^2, m_3^2, m_1^2, m_2^2) \nonumber\\
&\quad - C_{001}(m_Z^2, q^2, m_Z^2, m_3^2, m_2^2, m_1^2) \Big] \nonumber\\
&= \frac{g^3}{16\pi^2 c_W^3}\, g_{Z12} g_{Z13} g_{Z23} \Big[ C_{001}(q^2, m_Z^2, m_Z^2, m_1^2, m_2^2, m_3^2) \nonumber\\
&\quad - C_{001}(q^2, m_Z^2, m_Z^2, m_2^2, m_1^2, m_3^2) \Big],
\label{eq:c1_ZZZ}
\end{align}
where in the last expression we have used the result,
\begin{equation}
C_{001}(m_Z^2, q^2, m_Z^2, m_3^2, m_2^2, m_1^2) = C_{001}(q^2, m_Z^2, m_Z^2, m_1^2, m_2^2, m_3^2),
\label{eq:C001_id}
\end{equation}
and the couplings are given by
\begin{equation}
    g_{Zij} = R_{i,3} R_{j,1} + R_{i,4} R_{j,2} - R_{i,1} R_{j,3} - R_{i,2} R_{j,4}.
\end{equation}
Now, although $C_{001}$ is UV divergent, this divergence cancels in Eq.~(\ref{eq:c1_ZZZ}), due to the antisymmetry in $g_{Z12}$. To get the final result, we define,
\begin{equation}
f_{ijk} \equiv g_{Zij} g_{Zik} g_{Zjk},
\label{eq:fijk}
\end{equation}
which is totally antisymmetric in $i, j, k = 1, \dots, 4$. We then obtain
\begin{equation}
c_1(q^2) = \frac{e^3}{2\pi^2 s_{2W}^3} \sum_{i,j,k} f_{ijk}\, C_{001}(q^2, m_Z^2, m_Z^2, m_i^2, m_j^2, m_k^2).
\label{eq:c1_sum}
\end{equation}
Now using Eq.~(\ref{eq:f4_c1}), we get
\begin{equation}
f_4^{ZZZ}(q^2) = -\frac{m_Z^2}{q^2 - m_Z^2}\, 
\frac{2\alpha}{\pi s_{2W}^3} \sum_{i,j,k}
f_{ijk}\, C_{001}(q^2, m_Z^2, m_Z^2, m_i^2, m_j^2, m_k^2),
\label{form_factorzzz}
\end{equation}
where $\alpha$ is the electromagnetic coupling constant and $C_{001}$
is a \texttt{LoopTools}  \cite{Hahn:1998yk} function.
The result in Eq.~\eqref{form_factorzzz} is consistent with the
expression obtained in Ref.~\cite{Cordero-Cid:2020yba}
within the restrictive dark hierarchy limit,
upon accounting for the different conventions for the
scalar-gauge couplings and the permutation of the arguments
of the Passarino--Veltman functions.

\subsection{\textit{ZWW} at 1-loop}

We now turn to the CP-violating contribution from the 1-loop diagrams for the $ZWW$ vertex. As this vertex has a tree-level contribution, we have to be careful isolating the correct terms. We consider that the two $W$ bosons with momenta $q_1$ and $q_2$ are on-shell and that the $Z$ with momentum $p_1 = q_1 + q_2$ is off-shell. We will use the Lorentz decomposition of Ref.~\cite{Grzadkowski:2016lpv}, but to match conventions we will compare the tree-level vertex in our conventions~\cite{Romao:2012pq} with their Eq.~(4.1a). We consider the outgoing $W^{+\alpha}$ with momentum $q_1$ and the outgoing $W^{-\beta}$ with momentum $q_2$.
We get~\cite{Romao:2012pq},
\begin{equation}
i\, \Gamma_{ZWW}^{\text{tree}\,\mu\alpha\beta} = i g c_W \Big[ g^{\alpha\beta}(q_1 - q_2)^\mu + g^{\alpha\mu}(-q_1 - p_1)^\beta + g^{\beta\mu}(p_1 + q_2)^\alpha \Big],
\label{eq:ZWW_tree}
\end{equation}
which, when compared to their Eq.~(4.1a), shows that there is an overall sign difference. So we write,
\begin{equation}
\Gamma_{ZWW}^{\mu\alpha\beta} = g c_W \Big[ f_1^Z (q_1 - q_2)^\mu g^{\alpha\beta} + f_3^Z (p_1^\alpha g^{\mu\beta} - p_1^\beta g^{\mu\alpha}) + i f_4^Z (p_1^\alpha g^{\mu\beta} + p_1^\beta g^{\mu\alpha}) + \cdots \Big],
\label{eq:ZWW_decomp}
\end{equation}
where the dots refer to other CP-conserving terms that are not needed here.
We note that the tree-level coupling leads to
\begin{equation}
f_1^Z = 1, \qquad f_3^Z = 2, \qquad f_4^Z = 0.
\label{eq:ZWW_tree_ff}
\end{equation}
So, the strategy will be to find the terms proportional to $p_1^\alpha$ and $p_1^\beta$, which we define in the following way,
\begin{align}
\Gamma_{ZWW}^{\mu\alpha\beta} &= c_1 p_1^\alpha g^{\mu\beta} + c_2 p_1^\beta g^{\mu\alpha} + \cdots \nonumber\\
&= \frac{c_1 + c_2}{2}(p_1^\alpha g^{\mu\beta} + p_1^\beta g^{\mu\alpha}) + \frac{c_1 - c_2}{2}(p_1^\alpha g^{\mu\beta} - p_1^\beta g^{\mu\alpha}) + \cdots,
\label{eq:ZWW_c1c2}
\end{align}
leading to
\begin{equation}
f_3^Z = \frac{c_1 - c_2}{2 g c_W}, \qquad i f_4^Z = \frac{c_1 + c_2}{2 g c_W}.
\label{eq:ZWW_f3f4}
\end{equation}
In the end the divergences will cancel in $f_4^Z$ and will add up in $f_3^Z$.

There are 107 1-PI diagrams for this process. However only 24 contribute to the required structure. In order to write a general structure we just select 2 diagrams of Fig.~\ref{fig:gauge_loops} that have the manifest antisymmetry in $1 \leftrightarrow 2$, those being $\{h_i, h_j, H_k^\pm\} = \{h_1 \leftrightarrow h_2, h_2 \leftrightarrow h_1, H^+_1\}$.
Using \texttt{FeynMaster}, we obtain for $c_1$, $c_2$,
\begin{align} 
c_1 &= \frac{-i g^3}{16\pi^2 c_W}\, g_{Z12} \Big[ g_{W12} g_{W11}^* \Big( C_{00}(m_W^2, m_W^2, q^2, m_1^2, m_{H_1^\pm}^2, m_2^2) \nonumber\\
&\quad + C_{001}(m_W^2, m_W^2, q^2, m_1^2, m_{H_1^\pm}^2, m_2^2) + C_{001}(m_W^2, q^2, m_W^2, m_{H_1^\pm}^2, m_2^2, m_1^2) \Big) \nonumber\\
&\quad - g_{W11} g_{W12}^* \Big( C_{00}(m_W^2, m_W^2, q^2, m_1^2, m_{H_1^\pm}^2, m_2^2) \nonumber\\
&\quad + C_{001}(m_W^2, m_W^2, q^2, m_1^2, m_{H_1^\pm}^2, m_2^2) + C_{001}(m_W^2, q^2, m_W^2, m_{H_1^\pm}^2, m_1^2, m_2^2) \Big) \Big],
\label{eq:ZWW_c1_raw}
\end{align}
\begin{align}
c_2 &= \frac{i g^3}{16\pi^2 c_W}\, g_{Z12} \Big[ g_{W11} g_{W12}^* C_{001}(m_W^2, q^2, m_W^2, m_{H_1^\pm}^2, m_1^2, m_2^2) \nonumber\\
&\quad - g_{W12} g_{W11}^* C_{001}(m_W^2, q^2, m_W^2, m_{H_1^\pm}^2, m_2^2, m_1^2) \Big],
\label{eq:ZWW_c2_raw}
\end{align}
where
\begin{equation}
    g_{Wki} = Q_{k1} \left(-i R_{i1}+R_{i3} \right) + Q_{k2} \left( -i R_{i2}+R_{i4} \right).
\end{equation}
We note that while $c_2$ only depends on $C_{001}$, $c_1$ also depends on $C_{00}$.
In fact, this is just an artifact of the way \texttt{FeynCalc}
does the loop integration.
We use the identity,
\begin{align}
0 &= C_{00}(m_W^2, m_W^2, q^2, m_1^2, m_{H_1^\pm}^2, m_2^2) + C_{001}(m_W^2, m_W^2, q^2, m_1^2, m_{H_1^\pm}^2, m_2^2) \nonumber\\
&\quad + C_{001}(m_W^2, q^2, m_W^2, m_{H_1^\pm}^2, m_2^2, m_1^2) + C_{001}(m_W^2, q^2, m_W^2, m_{H_1^\pm}^2, m_1^2, m_2^2),
\label{eq:C00_C001_id}
\end{align}
in order to write the final result as,
\begin{align}
c_1 &= \frac{i g^3}{16\pi^2 c_W}\, g_{Z12} \Big[ g_{W12} g_{W11}^* C_{001}(m_W^2, q^2, m_W^2, m_{H_1^\pm}^2, m_1^2, m_2^2) \nonumber\\
&\quad - g_{W11} g_{W12}^* C_{001}(m_W^2, q^2, m_W^2, m_{H_1^\pm}^2, m_2^2, m_1^2) \Big],
\label{eq:ZWW_c1_clean}
\end{align}
\begin{align}
c_2 &= \frac{i g^3}{16\pi^2 c_W}\, g_{Z12} \Big[ g_{W11} g_{W12}^* C_{001}(m_W^2, q^2, m_W^2, m_{H_1^\pm}^2, m_1^2, m_2^2) \nonumber\\
&\quad - g_{W12} g_{W11}^* C_{001}(m_W^2, q^2, m_W^2, m_{H_1^\pm}^2, m_2^2, m_1^2) \Big].
\label{eq:ZWW_c2_clean}
\end{align}

We next examine the divergences.
Using FeynMaster, we find
\begin{align}
\mathrm{Div}[c_1] &= -\frac{i g^3 \Delta_\epsilon}{192\pi^2 c_W}\, g_{Z12}(g_{W12} g_{W11}^* - g_{W11} g_{W12}^*),
\label{eq:Div_c1}\\
\mathrm{Div}[c_2] &= +\frac{i g^3 \Delta_\epsilon}{192\pi^2 c_W}\, g_{Z12}(g_{W12} g_{W11}^* - g_{W11} g_{W12}^*),
\label{eq:Div_c2}
\end{align}
which confirms that the divergences cancel in $c_1 + c_2$ and add up in $c_1 - c_2$, as required.

Now, we can use Eq.~(\ref{eq:ZWW_f3f4}) to obtain the final result,
\begin{align}
f_4^{ZWW} &= \frac{g^2}{32\pi^2 c_W^2}\, g_{Z12}(g_{W11} g_{W12}^* + g_{W11}^* g_{W12}) \Big[ C_{001}(m_W^2, q^2, m_W^2, m_{H_1^\pm}^2, m_1^2, m_2^2) \nonumber\\
&\quad - C_{001}(m_W^2, q^2, m_W^2, m_{H_1^\pm}^2, m_2^2, m_1^2) \Big] \nonumber\\
&= \frac{\alpha}{\pi s_{2W}^2}\, g_{Z12}\, \mathrm{Re}(g_{W11} g_{W12}^*) \Big[ C_{001}(m_W^2, q^2, m_W^2, m_{H_1^\pm}^2, m_1^2, m_2^2) \nonumber\\
&\quad - C_{001}(m_W^2, q^2, m_W^2, m_{H_1^\pm}^2, m_2^2, m_1^2) \Big],
\label{eq:f4Z_12}
\end{align}
which shows explicitly that the divergences cancel. Now we define
\begin{equation}
g_{ijk} = g_{Zij}\, \mathrm{Re}(g_{Wki} g_{Wkj}^*),
\label{eq:gijk}
\end{equation}
antisymmetric in $i \leftrightarrow j$, and we get for the final result
\begin{equation}\label{formfactorzww}
f_4^{ZWW} = \frac{\alpha}{\pi s_{2W}^2} \sum_{i,j=1}^{4} \sum_{k=1}^{2} g_{ijk}\, C_{001}(m_W^2, q^2, m_W^2, m_{H_k^\pm}^2, m_i^2, m_j^2).
\end{equation}

\section{\label{sec:sampling}Sampling Method}

To explore the viable parameter space of the model, we employ the
black-box optimization strategy first introduced in
Ref.~\cite{deSouza:2022uhk} and subsequently applied to
phenomenological studies of extended Higgs sectors in
Refs.~\cite{Romao:2024gjx,deSouza:2025bpl,Boto:2025ovp,Boto:2025mmn,
Boto:2026gzj,deSouza:2026sta,Biermann:2026wzh}.
The method does not rely on an existing training dataset, but instead
guides the sampling of the parameter space based on the evaluation of
previously generated points. Each of the theoretical and experimental
constraints discussed above is implemented through a constraint function
\begin{equation}
    C(\mathcal{O}) = \max(0, -\mathcal{O} + \mathcal{O}_{LB},
    \mathcal{O} - \mathcal{O}_{UB}),
\end{equation}
where $\mathcal{O}_{LB}$ and $\mathcal{O}_{UB}$ denote the lower and upper
bounds on the quantity $\mathcal{O}$, respectively. The individual
constraint functions are combined into a single loss function,
\begin{equation}\label{eq:lossf}
    L(\hat{\theta}) = \sum_{i=1}^{N_c} C(\mathcal{O}_i(\hat{\theta})),
\end{equation}
where $\hat{\theta}$ denotes the vector of input parameters and $N_c$
is the number of constraints considered. In this way, both theoretical
and experimental constraints enter the same loss function, with $L=0$
if and only if all constraints are satisfied.

The algorithm employed to minimize the loss function is the Covariance
Matrix Adaptation Evolution Strategy (CMA-ES)~\cite{Hansen2001,
hansen2023cmaevolutionstrategytutorial}, augmented with a novelty reward
mechanism based on the Histogram-Based Outlier Score (HBOS)~\cite{HBOS},
as described in Ref.~\cite{Romao:2024gjx}. The latter penalizes
the sampling of regions in parameter and/or observable space that
have already been extensively explored, favouring the exploration
of new viable regions. In the present study,
we exploit this feature to explore the CP-violating form factors
$f_4^{ZZZ}$ and $f_4^{ZWW}$, with particular emphasis on their
largest attainable magnitudes, whilst satisfying all constraints,
notably reproducing the observed dark matter relic abundance and evading current dark matter searches.

We fix $v=246~\mathrm{GeV}$ and $m_h=125.09~\mathrm{GeV}$.
We perform separate scans for the low- and high-mass regimes,
with $m_{h_1}\in[50,120]~\mathrm{GeV}$ and
$m_{h_1}\in[130,1000]~\mathrm{GeV}$, respectively.
In both regimes, the remaining independent parameters are sampled
within the following ranges:
\begin{subequations}\label{eq:scan_ranges}
\begin{align}
    \alpha,\, \gamma_{1,\ldots,6} 
    &\in [-\pi/2,\pi/2], \\
    m_{H_1^\pm},\,m_{H_2^\pm}
    &\in [70,1000]~\mathrm{GeV}, \\
    \lambda_{1,2,4,5,6,7},\, 
    \text{Re}(\lambda_{10}),\,\text{Im}(\lambda_{10})
    &\in [\pm10^{-3},\pm10^{1}].
\end{align}
\end{subequations}

\begin{figure}[H]
    \centering
    \begin{minipage}{0.5\textwidth}
        \centering
        \includegraphics[width=\linewidth]{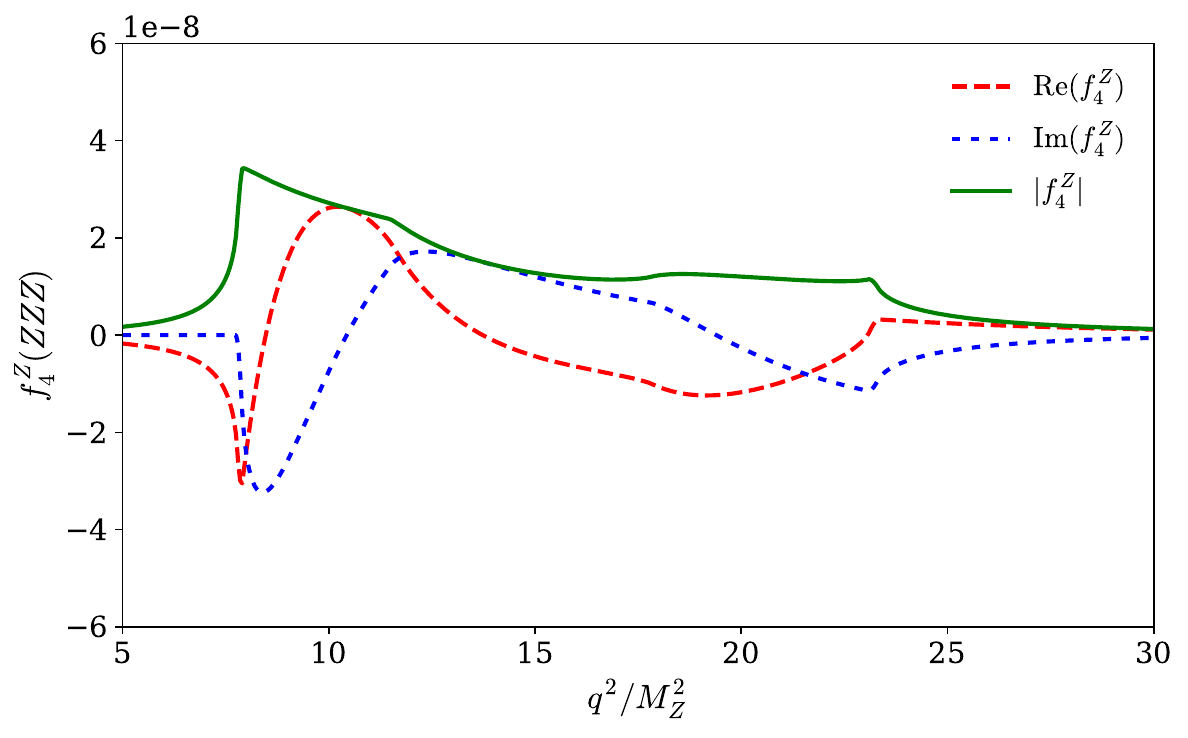}
        % Optional sub-caption for the first plot
        % \caption{Form factor for lower mass.} 
        \label{fig:ffzzz_low_mass}
    \end{minipage}\hfill
    \begin{minipage}{0.5\textwidth}
        \centering
        \includegraphics[width=\linewidth]{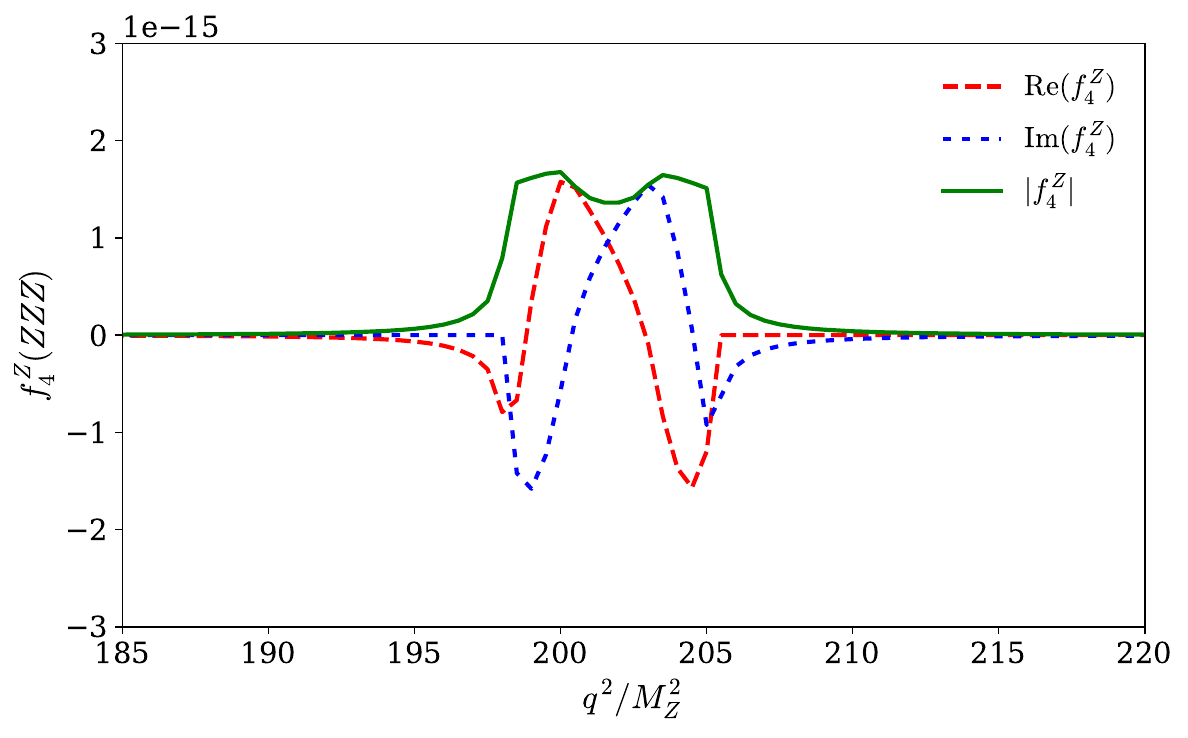}
        % Optional sub-caption for the second plot
        % \caption{Form factor for higher mass.}
        \label{fig:ffzzz_high_mass}
    \end{minipage}
    \caption{The CP-violating form factor $f_4^{ZZZ}$ of the $ZZZ$ vertex, for $m_{h_1} = 62.8$ GeV (Left) and $m_{h_1} = 633.8$ GeV (Right), as a function of the squared off-shell Z boson four-momentum $q^2$ normalized to $m_Z^2$.}
    \label{fig:form_factors}
\end{figure}

\begin{figure}[H]
    \centering
    \begin{minipage}{0.5\textwidth}
        \centering
        \includegraphics[width=\linewidth]{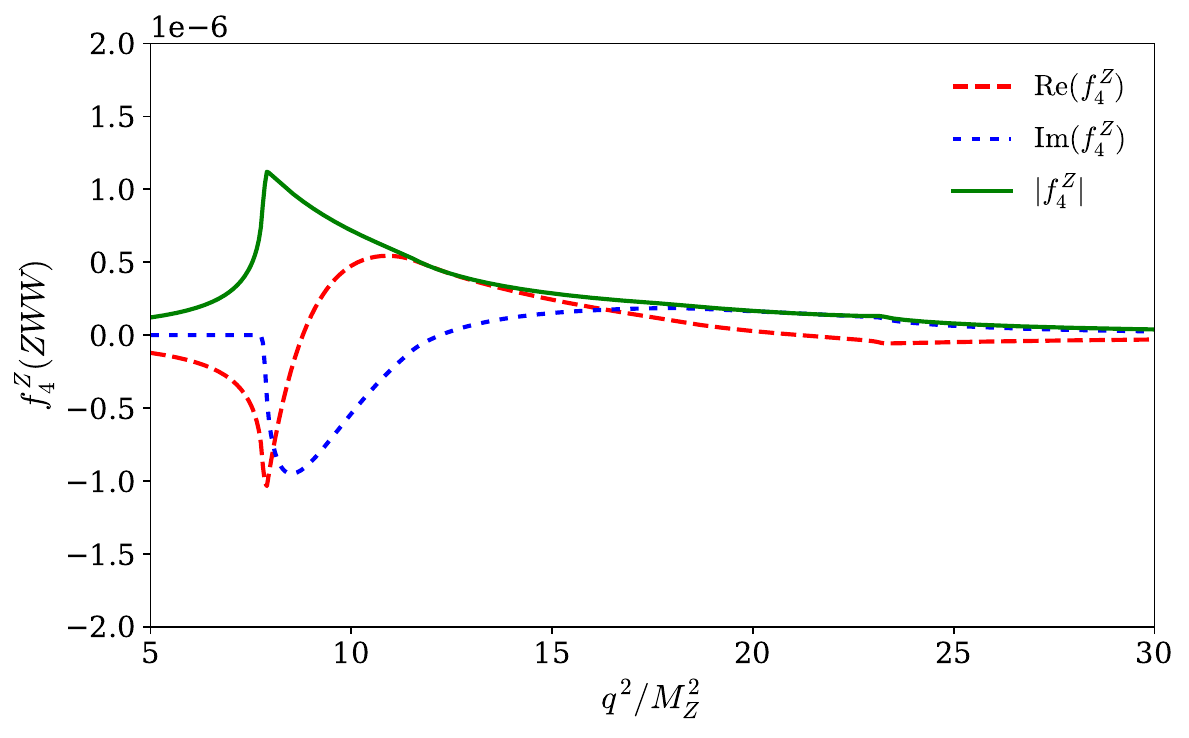}
        % Optional sub-caption for the first plot
        % \caption{Form factor for lower mass.} 
        \label{fig:ffzww_low_mass}
    \end{minipage}\hfill
    \begin{minipage}{0.5\textwidth}
        \centering
        \includegraphics[width=\linewidth]{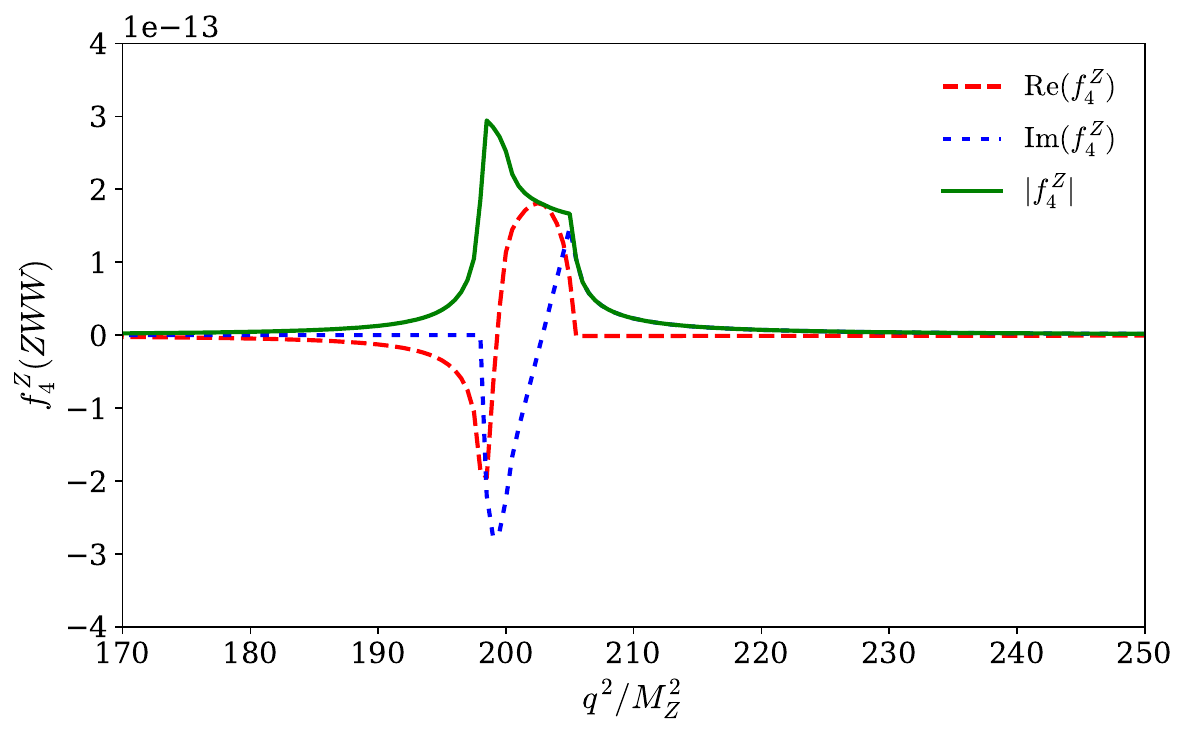}
        % Optional sub-caption for the second plot
        % \caption{Form factor for higher mass.}
        \label{fig:ffzww_high_mass}
    \end{minipage}
    \caption{The CP-violating form factor $f_4^{ZWW}$ of the $ZWW$ vertex, for $m_{h_1} = 62.8$ GeV (Left) and $m_{h_1} = 633.8$ GeV (Right), as a function of the squared off-shell Z boson 4-momentum $q^2$ normalized to $m_Z^2$.}
    \label{fig:form_factorsZWW}
\end{figure}

\section{\label{sec:results}Results}

Figures \ref{fig:form_factors} and \ref{fig:form_factorsZWW}
show the evolution of $f_4^{ZZZ}$ and $f_4^{ZWW}$ with the 4-momentum of the off-shell Z boson,
for the $ZZZ$ and $ZWW$ vertices (respectively) 
for two points generated by the algorithm mentioned previously.
From the figures, we can infer that the magnitude of the
CP-violating form factors \(f_4^{ZZZ}\) and \(f_4^{ZWW}\) exhibit a strong dependence
on both the specific gauge interaction and the mass of the lightest dark scalar, \(m_{h_1}\).
This is also apparent from Eqs.~\eqref{form_factorzzz} and \eqref{formfactorzww}.
Comparing the two interaction channels reveals that the anomalous
gauge couplings are significantly more pronounced for the \(ZWW\)
vertex than for the \(ZZZ\) vertex. Furthermore, the distributions
clearly demonstrate a decoupling effect as the mass of the lightest scalar increases.
When \(m_{h_1}\) is raised from $62.7868$ GeV to $633.762$ GeV,
the peak amplitude of \(f_4^{ZZZ}\) for the \(ZZZ\) vertex drops precipitously
from the order of \(10^{-8}\) to \(10^{-15}\). A similarly drastic
reduction from \(10^{-6}\) to \(10^{-13}\) is observed for the \(ZWW\) vertex,
confirming that, for these parameters, heavier dark scalars leave a
substantially weaker CP-violating footprint on the visible sector.
It must be emphasized that these observations reflect the behavior
of the chosen points and cannot be strictly generalized to the entire model.

\begin{figure}[H]
    \centering
    \begin{minipage}{0.48\textwidth}
        \centering
        \includegraphics[width=\linewidth]{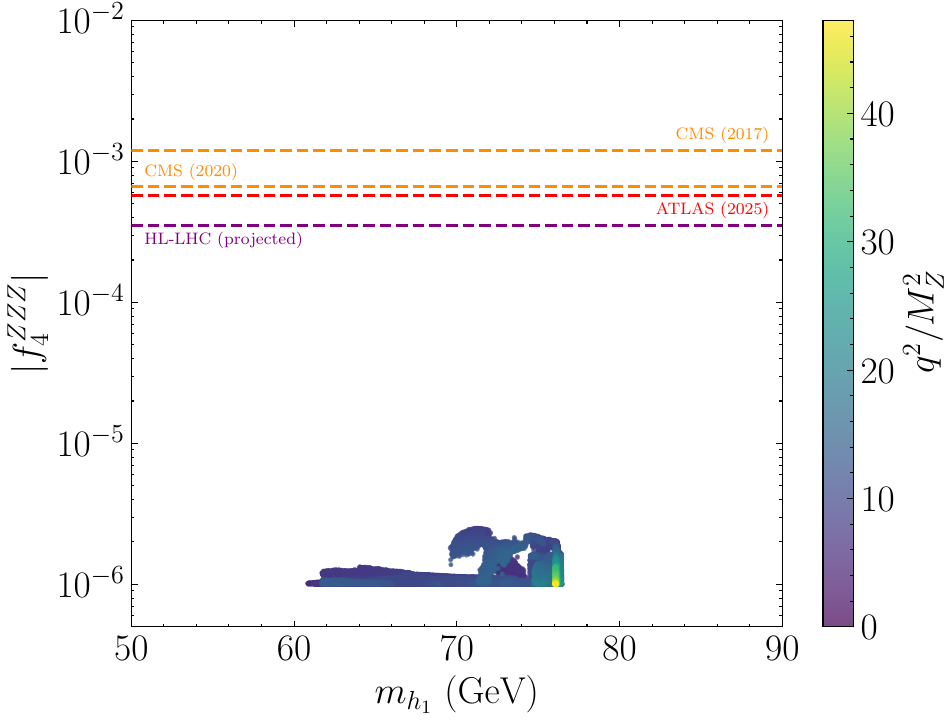}
        \label{fig:fzzz_low_mass}
    \end{minipage}\hfill
    \begin{minipage}{0.48\textwidth}
        \centering
        \includegraphics[width=\linewidth]{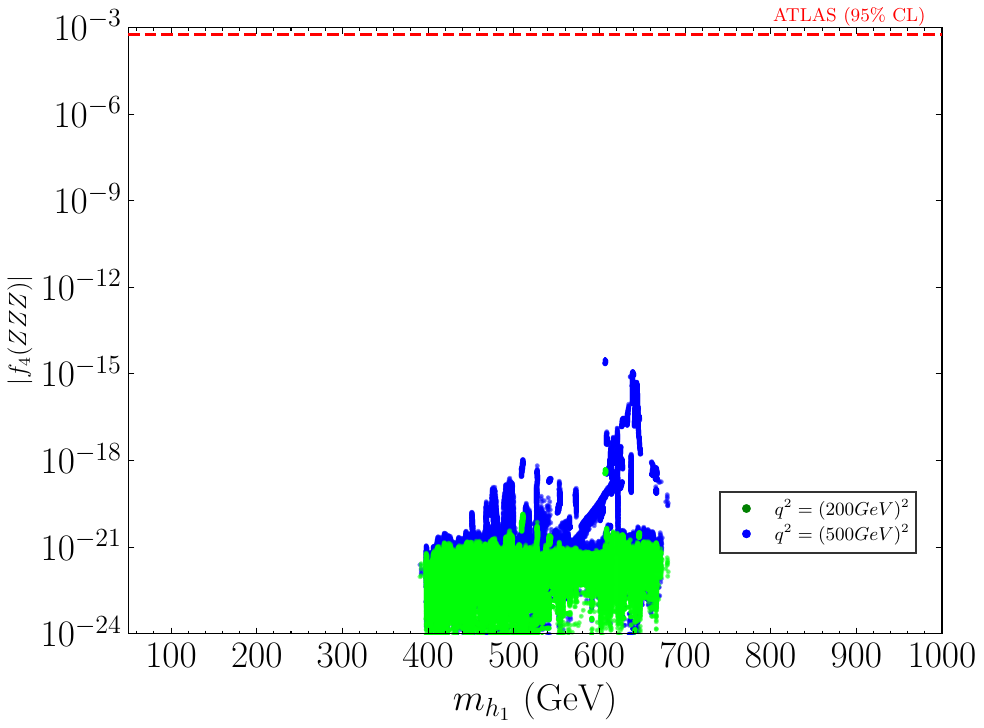}
        \label{fig:fzzz_high_mass}
    \end{minipage}
    \caption{Magnitude of the CP-violating form factor $|f_4^{ZZZ}|$ of the $ZZZ$ vertex as a function of the DM candidate mass $m_{h_1}$,
for parameter points satisfying all theoretical and experimental 
constraints. (Left) Low-mass regime with the incoming momentum $q$ varied as a free parameter; the color bar indicates $q^2/M_Z^2$. Horizontal dashed lines show the 95\% CL upper bounds from CMS~(2017)~\cite{CMS:2017dzg}, CMS~(2020)~\cite{CMS:2020gtj} (orange), and ATLAS~(2025)~\cite{ATLAS:2025yzd} (red), along with the projected HL-LHC sensitivity~\cite{Brica:2026CPV} (purple). (Right) High-mass regime,  with the form factor evaluated at fixed momentum $q^2 = (200\,\mathrm{GeV})^2$ (green) and $q^2 = (500\,\mathrm{GeV})^2$ (blue). The red dashed line represents 
the ATLAS (2025) exclusion limit.}
    \label{fig:mass_fzz}
\end{figure}

\begin{figure}[H]
    \centering
    \begin{minipage}{0.48\textwidth}
        \centering
        \includegraphics[width=\linewidth]{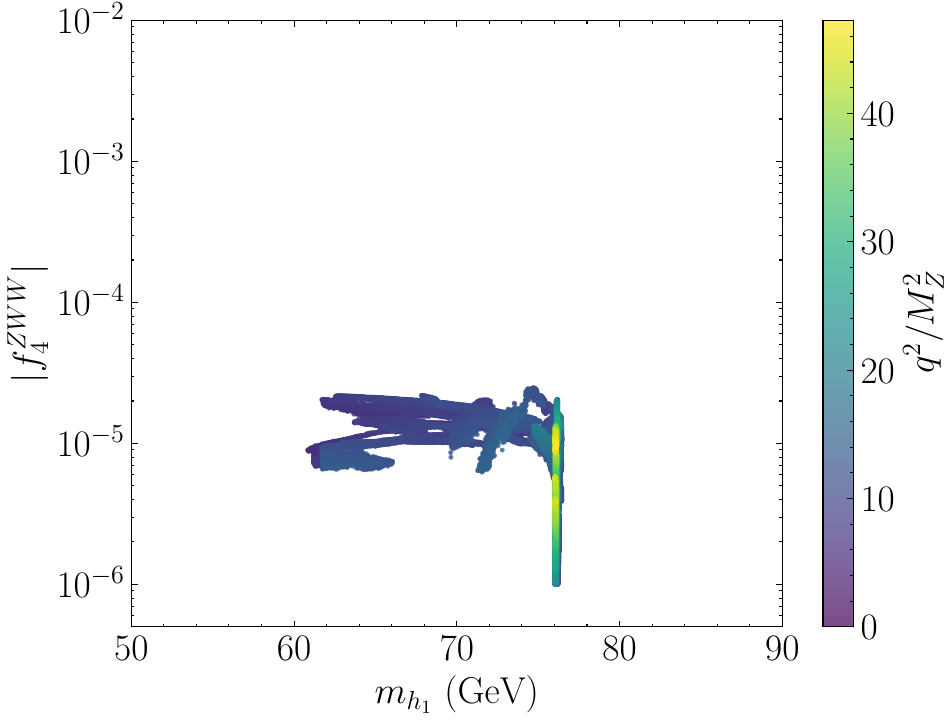}
        \label{fig:fzww_low_mass}
    \end{minipage}\hfill
    \begin{minipage}{0.48\textwidth}
        \centering
        \includegraphics[width=\linewidth]{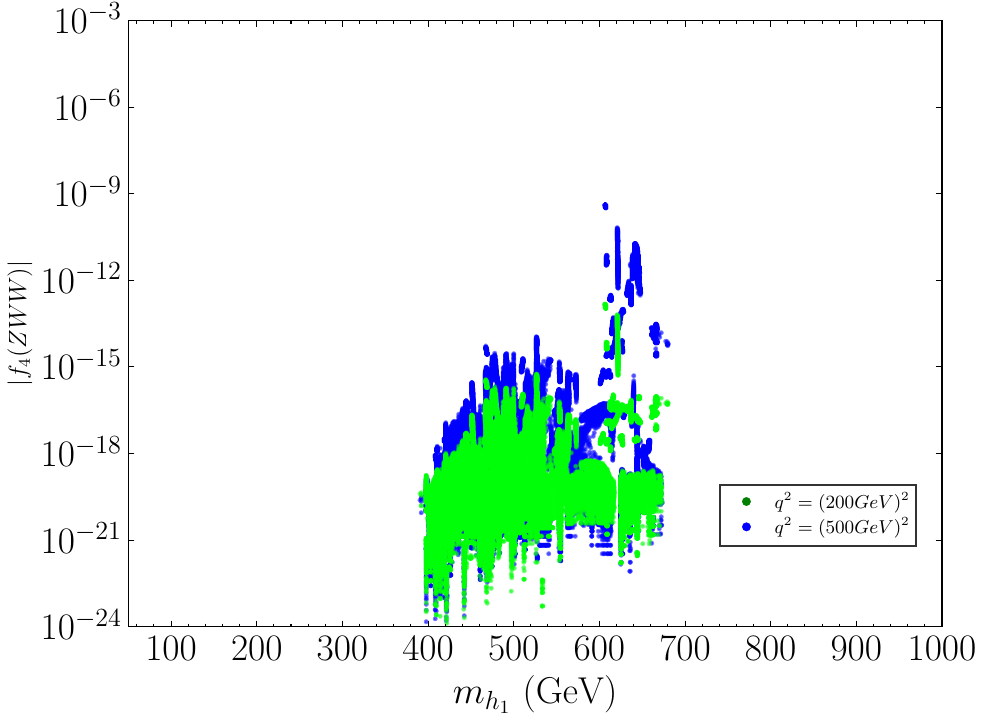}
        \label{fig:fzww_high_mass}
    \end{minipage}
    \caption{Magnitude of the CP-violating form factor $|f_4^{ZWW}|$ of the $ZWW$ vertex as a function of the DM candidate mass $m_{h_1}$, 
for parameter points satisfying all theoretical and experimental 
constraints. (Left) Low-mass regime with the incoming momentum $q$ treated as a free parameter; the color scale indicates $q^2/M_Z^2$. (Right) High-mass regime, with the form factor evaluated at fixed momentum $q^2 = (200\,\mathrm{GeV})^2$ (green) and $q^2 = (500\,\mathrm{GeV})^2$ (blue).}
    \label{fig:mass_fzww}
\end{figure}

Drawing model-wide conclusions requires a comprehensive scan of the viable
parameter space to evaluate \(f_4^{ZZZ}\) and \(f_4^{ZWW}\) across all valid parameter
configurations as a function of both the squared off-shell Z boson
four-momentum and the mass of the lightest dark scalar.
We use our method to identify points that maximize these form factors.
The results are shown in Figs.~\ref{fig:mass_fzz} and \ref{fig:mass_fzww}. 

We also show in the figures
the most stringent current experimental constraints on the CP-violating 
$ZZZ$ form factor obtained by CMS and ATLAS, yielding 
the observed 95\% confidence intervals 
$f_4^{ZZZ}\in[-6.6,6.0]\times10^{-4}$ and 
$f_4^{ZZZ}\in[-5.7,5.7]\times10^{-4}$, respectively~\cite{CMS:2020gtj,ATLAS:2025yzd}. 
The sensitivity at the HL-LHC is estimated to reach 
$|f_4^{ZZZ}|\lesssim(3-4)\times10^{-4}$~\cite{Brica:2026CPV}. The experimental limits are obtained under the assumption of momentum-independent anomalous couplings. Since the loop-induced form factors considered here are generally complex and momentum dependent, these limits are shown for illustrative purposes only, providing an indication of the current experimental sensitivity.
Although further improvements are anticipated at future colliders, 
such as the FCC, dedicated sensitivity studies for the CP-violating 
form factors considered are still needed. 

After performing the global scan of the model, we confirm that $|f_4^{ZZZ}|$ and $|f_4^{ZWW}|$ are larger at lower mass scales and that the anomalous gauge couplings are much larger for the \(ZWW\) vertex than for the \(ZZZ\) vertex.  In the low-mass regime, we ran CMA-ES with the incoming momentum $q$ treated as a free parameter, $|q| \in [182.376, 1000]$ GeV, enabling us to explore the maximum attainable values of $|f_4^Z|$ across both the mass spectrum and momentum. At higher mass scales, however, the form factors in Eqs.~\eqref{form_factorzzz} and~\eqref{formfactorzww} become highly sensitive to both the scalar masses and $q$, making the unconstrained search inefficient. Following Refs.~\cite{Belusca-Maito:2017iob}, we therefore fixed the momentum at $q = 200\,\mathrm{GeV}$ and $q = 500\,\mathrm{GeV}$ in this regime.
Notice that, despite our extensive parameter scan,
the largest values found in our scans are
$|f_4^{ZZZ}| \sim 2.5 \times 10^{-6}$ and 
$|f_4^{ZWW}| \sim 2.4 \times 10^{-5}$.
This is in line with the results obtained for $|f_4^{ZZZ}|$
in the scans of Refs.~\cite{Belusca-Maito:2017iob,Azevedo:2018fmj}.

\section{\label{sec:conclusion}Conclusion}

In this work, we have investigated the possibility of probing CP
violation in an inert three-Higgs-doublet model through its
manifestation in the visible sector. In particular, we have
calculated the CP-violating form factors associated with the
$ZZZ$ and $ZW^+W^-$ vertices, $f_4^{ZZZ}$ and $f_4^{ZWW}$,
without imposing additional relations among the independent
parameters of the scalar potential. The model contains two inert
doublets, whose mixing and complex parameters provide a source of
CP violation in the dark sector. Although the inert scalars do not
couple directly to Standard Model fermions, their effects can
nevertheless be transmitted to visible-sector observables through
loop-induced interactions.

A central part of this work has been the comprehensive theoretical
and phenomenological analysis required to identify viable
configurations of the model. We have derived the boundedness-from-below
and perturbative unitarity conditions, investigated the global nature
of the electroweak vacuum, and imposed the constraints from
electroweak precision observables. We have also taken into account
collider searches, Higgs measurements, the observed dark matter relic
abundance and the constraints from direct detection experiments.
Consequently, the parameter configurations considered in our analysis
satisfy the theoretical consistency requirements and the relevant
experimental constraints simultaneously.

Importantly, our analysis makes no assumptions corresponding to
special limits such as dark democracy or dark hierarchy. We have
therefore considered the full parameter space of the scalar potential
compatible with the imposed symmetry, retaining its independent
parameters and allowing for the general mixing and CP-violating
structure of the dark sector. Exploring this parameter space while
simultaneously satisfying all constraints represents a substantial
computational challenge. This has been made possible by the powerful
machine-learning-assisted sampling method employed in this work,
based on the Covariance Matrix Adaptation Evolution Strategy and
a novelty reward mechanism. By guiding the search towards viable
and previously unexplored regions, this method has allowed us to
explore the general parameter space and identify configurations
that maximize the CP-violating form factors, without restricting
the analysis to particular benchmark limits or simplified
parameter relations.

Our results show that the magnitude of the CP-violating form factors
depends strongly on the dark scalar mass scale and on the gauge
interaction under consideration. In particular, the $ZWW$ vertex
can exhibit substantially larger CP-violating effects than the
$ZZZ$ vertex. The scan confirms that the largest values are attained
at lower dark scalar masses, while increasing the mass scale leads
to a suppression of the loop-induced effects in the visible sector.
The largest values found in our analysis are
$|f_4^{ZZZ}|\sim 2.5\times10^{-6}$ and
$|f_4^{ZWW}|\sim 2.4\times10^{-5}$.
Although these values remain below the present experimental limits
on the $ZZZ$ form factor, they demonstrate that CP violation in
an otherwise inaccessible dark sector can induce non-vanishing
CP-odd gauge interactions among Standard Model particles.
The larger values obtained for the $ZWW$ channel also motivate
further dedicated studies of its experimental sensitivity.

We have performed a similar preliminary scan for the
$\mathbb{Z}_2$-symmetric 3HDM.
Despite its enlarged parameter space
(with respect to the $\mathbb{Z}_2 \times \mathbb{Z}_2$-symmetric 3HDM),
the maximum values obtained for $|f_4^{ZZZ}|$ and
$|f_4^{ZWW}|$ are comparable.

The results of this work show that loop-induced CP-violating
gauge interactions provide a complementary way of probing
extended scalar sectors, even when the new particles belong
to an inert dark sector. They also illustrate the importance
of exploring the general parameter space of such models:
restricting the analysis to particular benchmark scenarios
may overlook viable configurations with significantly different
phenomenological properties. The combination of a complete
theoretical analysis, current experimental constraints and
machine-learning-assisted exploration therefore provides a
systematic framework for investigating CP violation in
an extended dark sector and its possible manifestations
in precision measurements of electroweak gauge interactions.

%We have performed a similar preliminary scan for the $\mathbb{Z}_2$-symmetric 3HDM.
%Despite its enlarged parameter space
%(with respect to the $\mathbb{Z}_2 \times \mathbb{Z}_2$ -symmetric 3HDM),
%the maximum values obtained for $|f_4^{ZZZ}|$ and 
%$|f_4^{ZWW}|$ are comparable.

\section*{Acknowledgments}
\noindent
This work is supported in part by the Portuguese
Fundação para a Ciência e Tecnologia (FCT) under
Contracts UIDB/00777/2020, and UIDP/00777/2020.
The FCT projects are partially funded through
POCTI (FEDER), COMPETE, QREN, and the EU.
The research of R.B. is supported by the Deutsche Forschungsgemeinschaft
(DFG, German Research Foundation) under grant 396021762 - TRR 257. 
The work of T.P.R. is supported in part by the Calouste Gulbenkian Foundation
through the \textit{Novos Talentos em Física 2025/2026} scholarship programme, and by a Research
Initiation Grant (\textit{Bolsa de Iniciação à Investigação}) funded by national
funds through FCT/MCTES (PIDDAC) under project 2024.01362.CERN (PDM-QUEST).

The authors acknowledge the limited use of OpenAI's ChatGPT for proofreading purposes, namely spelling and grammatical corrections and assistance with notational consistency. All scientific content, including the underlying ideas, calculations, and results, is entirely the responsibility of the authors, who vetted all modifications.

\appendix

\section{\label{appendix-redundancy}Reduction of a
general unitary matrix to the two-parameter matrix $Q$}

Let us define the charged mass matrix $M_{\text{ch}}^2$ as a general $2 \times 2$ Hermitian matrix $M$:
\begin{equation}
M = \begin{bmatrix} A & B \\ B^* & C \end{bmatrix},
\end{equation}
where $A$ and $C$ are real diagonal elements, and $B = |B|e^{i\theta_B}$ is the complex off-diagonal element.

We wish to show that the two-parameter unitary matrix $Q$ diagonalizes $M_{\text{ch}}^2$:
\begin{equation}
Q = \begin{bmatrix} c_\alpha & -s_\alpha e^{i\phi} \\ s_\alpha e^{-i\phi} & c_\alpha \end{bmatrix},
\end{equation}
where $c_\alpha = \cos\alpha$ and $s_\alpha = \sin\alpha$. To achieve this, we must show that we can choose $\alpha$ and $\phi$ such that the off-diagonal elements of $Q M Q^\dagger$ are exactly zero. We calculate the $(1,2)$ entry of $Q M Q^\dagger$:
\begin{equation}
(Q M Q^\dagger)_{12} = (A - C) c_\alpha s_\alpha e^{i\phi} + B c_\alpha^2 - B^* s_\alpha^2 e^{i2\phi}.
\end{equation}
We require this to equal zero:
\begin{equation}
(A - C) c_\alpha s_\alpha e^{i\phi} + |B|e^{i\theta_B} c_\alpha^2 - |B|e^{-i\theta_B} s_\alpha^2 e^{i2\phi} = 0.
\end{equation}
To make the complex phases factor out, we fix $\phi = \theta_B$. With this, the equation simplifies to
\begin{equation}
(A - C) c_\alpha s_\alpha e^{i\phi} + |B|e^{i\phi} c_\alpha^2 - |B|e^{i\phi} s_\alpha^2 = 0.
\end{equation}
Since $e^{i\phi} \neq 0$, we can divide it out completely,
yielding~\footnote{The parametrisation
applies to the generic non-degenerate case; special cases (such as $C=A$)
must be treated separately.}
\begin{align}
\tan(2\alpha) &= \frac{2|B|}{C - A}.
\end{align}
Because $A$, $C$, and $|B|$ are all real numbers, this equation always has a real solution for $\alpha$. Therefore, by fixing $\phi = \arg(B)$ and $\alpha = \frac{1}{2}\arctan\left(\frac{2|B|}{C - A}\right)$, the two parameter matrix $Q$ diagonalizes $M$. With this result, we can show that the extra two phases are irrelevant. Any general unitary matrix $U$ that diagonalizes $M_{\text{ch}}^2$ can be decomposed into the product of a diagonal phase matrix $P$ and our specific rotation matrix $Q$:
\begin{equation}
U = P Q = \begin{bmatrix} e^{i\gamma_1} & 0 \\ 0 & e^{i\gamma_2} \end{bmatrix} \begin{bmatrix} c_\alpha & -s_\alpha e^{i\phi} \\ s_\alpha e^{-i\phi} & c_\alpha \end{bmatrix}.
\end{equation}
If we use this general $U$ to diagonalize the mass matrix:
\begin{equation}
U M_{\text{ch}}^2 U^\dagger = (P Q) M_{\text{ch}}^2 (P Q)^\dagger = P (Q M_{\text{ch}}^2 Q^\dagger) P^\dagger = P (D_{\text{ch}}^2) P^\dagger= D_{\text{ch}}^2 P P^\dagger= D_{\text{ch}}^2,
\end{equation}
since $P$ is diagonal and unitary.

\section{Bilinear Formalism \label{bilinar_formalism}}

The most general constant field configuration for the vacuum is
\begin{equation}\label{eq:vac}
  \Phi_1 = \frac{1}{\sqrt{2}}
  \begin{pmatrix}
    v_{cb1} \\
    \text{Re}(v_1) + i\,\text{Im}(v_1)
  \end{pmatrix}, \quad
  \Phi_2 = \frac{1}{\sqrt{2}}
  \begin{pmatrix}
    \text{Re}(v_{cb2}) + i\,\text{Im}(v_{cb2}) \\
    \text{Re}(v_2) + i\,\text{Im}(v_2)
  \end{pmatrix}, \quad
  \Phi_3 =
  \begin{pmatrix}
    0 \\
    \frac{v}{\sqrt{2}}
  \end{pmatrix}.
\end{equation}
Expanding the charged components in terms of canonically normalized real fluctuation fields as $w_i^+ = (w_{iR}^+ + i\,w_{iI}^+)/\sqrt{2}$ and $G^+ = (G_R^+ + i\,G_I^+)/\sqrt{2}$, we obtain the following 12 stationarity conditions:
\allowdisplaybreaks
\begin{align}
\label{eq:y1}\left\langle \frac{\partial V}{\partial y_1} \right\rangle &= \frac{1}{2} \Bigg( \text{Re}(v_1) \Big( 2 m_{11}^2 + (\lambda_5 + \lambda_8) v^2 + 2 \lambda_1 \big(\text{Re}(v_1)^2 + \text{Im}(v_1)^2 + v_{cb1}^2\big) \nonumber \\
&\quad + \lambda_4 \big(\text{Re}(v_2)^2 + \text{Im}(v_2)^2 + \text{Re}(v_{cb2})^2 + \text{Im}(v_{cb2})^2\big) + \lambda_7 \big(\text{Re}(v_2)^2 + \text{Im}(v_2)^2\big) \Big) \nonumber \\
&\quad + \lambda_7 v_{cb1} \big(\text{Re}(v_2)\text{Re}(v_{cb2}) + \text{Im}(v_2)\text{Im}(v_{cb2})\big) - 2\,\text{Re}(m_{12}^2)\text{Re}(v_2) + 2\,\text{Im}(m_{12}^2)\text{Im}(v_2) \nonumber \\
&\quad + 2\,\text{Re}(\lambda_{10}) \Big(\text{Re}(v_1)\big(\text{Re}(v_2)^2 - \text{Im}(v_2)^2\big) + 2\,\text{Re}(v_2)\text{Im}(v_1)\text{Im}(v_2) \nonumber \\
&\quad + v_{cb1}\big(\text{Re}(v_2)\text{Re}(v_{cb2}) - \text{Im}(v_2)\text{Im}(v_{cb2})\big)\Big) + 2\,\text{Im}(\lambda_{10}) \Big(\text{Re}(v_2)^2\text{Im}(v_1) \nonumber \\
&\quad - \text{Re}(v_2) v_{cb1}\text{Im}(v_{cb2}) - \text{Im}(v_2)\big(2\,\text{Re}(v_1)\text{Re}(v_2) + v_{cb1}\text{Re}(v_{cb2}) + \text{Im}(v_1)\text{Im}(v_2)\big)\Big) \nonumber \\
&\quad + 2 v^2 \big(\text{Re}(\lambda_{11})\text{Re}(v_1) + \text{Im}(\lambda_{11})\text{Im}(v_1)\big) \Bigg), \\
\label{eq:z1}\left\langle \frac{\partial V}{\partial z_1} \right\rangle &= \frac{1}{2} \Bigg( \text{Im}(v_1) \Big( 2 m_{11}^2 + (\lambda_5 + \lambda_8) v^2 + 2 \lambda_1 \big(\text{Re}(v_1)^2 + \text{Im}(v_1)^2 + v_{cb1}^2\big) \nonumber \\
&\quad + \lambda_4 \big(\text{Re}(v_2)^2 + \text{Im}(v_2)^2 + \text{Re}(v_{cb2})^2 + \text{Im}(v_{cb2})^2\big) + \lambda_7 \big(\text{Re}(v_2)^2 + \text{Im}(v_2)^2\big) \Big) \nonumber \\
&\quad + \lambda_7 v_{cb1} \big(\text{Im}(v_2)\text{Re}(v_{cb2}) - \text{Re}(v_2)\text{Im}(v_{cb2})\big) - 2\,\text{Re}(m_{12}^2)\text{Im}(v_2) - 2\,\text{Im}(m_{12}^2)\text{Re}(v_2) \nonumber \\
&\quad + 2\,\text{Re}(\lambda_{10}) \Big(-\text{Im}(v_1)\big(\text{Re}(v_2)^2 - \text{Im}(v_2)^2\big) + 2\,\text{Re}(v_1)\text{Re}(v_2)\text{Im}(v_2) \nonumber \\
&\quad + v_{cb1}\big(\text{Im}(v_2)\text{Re}(v_{cb2}) + \text{Re}(v_2)\text{Im}(v_{cb2})\big)\Big) + 2\,\text{Im}(\lambda_{10}) \Big(\text{Re}(v_1)\big(\text{Re}(v_2)^2 - \text{Im}(v_2)^2\big) \nonumber \\
&\quad + 2\,\text{Re}(v_2)\text{Im}(v_1)\text{Im}(v_2) + v_{cb1}\big(\text{Re}(v_2)\text{Re}(v_{cb2}) - \text{Im}(v_2)\text{Im}(v_{cb2})\big)\Big) \nonumber \\
&\quad + 2 v^2 \big(-\text{Re}(\lambda_{11})\text{Im}(v_1) + \text{Im}(\lambda_{11})\text{Re}(v_1)\big) \Bigg), \\
\label{eq:w1R}\left\langle \frac{\partial V}{\partial w_{1R}^+} \right\rangle &= \frac{1}{2} \Bigg( v_{cb1} \Big( 2 m_{11}^2 + \lambda_5 v^2 + 2 \lambda_1 \big(\text{Re}(v_1)^2 + \text{Im}(v_1)^2 + v_{cb1}^2\big) \nonumber \\
&\quad + \lambda_4 \big(\text{Re}(v_2)^2 + \text{Im}(v_2)^2 + \text{Re}(v_{cb2})^2 + \text{Im}(v_{cb2})^2\big) \Big) \nonumber \\
&\quad + \lambda_7 \Big( v_{cb1}\big(\text{Re}(v_{cb2})^2 + \text{Im}(v_{cb2})^2\big) + \text{Re}(v_{cb2})\big(\text{Re}(v_1)\text{Re}(v_2) + \text{Im}(v_1)\text{Im}(v_2)\big) \nonumber \\
&\quad + \text{Im}(v_{cb2})\big(\text{Re}(v_1)\text{Im}(v_2) - \text{Re}(v_2)\text{Im}(v_1)\big) \Big) - 2\,\text{Re}(m_{12}^2)\text{Re}(v_{cb2}) + 2\,\text{Im}(m_{12}^2)\text{Im}(v_{cb2}) \nonumber \\
&\quad + 2\,\text{Re}(\lambda_{10}) \Big( v_{cb1}\big(\text{Re}(v_{cb2})^2 - \text{Im}(v_{cb2})^2\big) + \text{Re}(v_{cb2})\big(\text{Re}(v_1)\text{Re}(v_2) + \text{Im}(v_1)\text{Im}(v_2)\big) \nonumber \\
&\quad + \text{Im}(v_{cb2})\big(\text{Re}(v_2)\text{Im}(v_1) - \text{Re}(v_1)\text{Im}(v_2)\big) \Big) + 2\,\text{Im}(\lambda_{10}) \Big( -2 v_{cb1}\text{Re}(v_{cb2})\text{Im}(v_{cb2}) \nonumber \\
&\quad + \text{Re}(v_{cb2})\big(\text{Re}(v_2)\text{Im}(v_1) - \text{Re}(v_1)\text{Im}(v_2)\big) - \text{Im}(v_{cb2})\big(\text{Re}(v_1)\text{Re}(v_2) + \text{Im}(v_1)\text{Im}(v_2)\big) \Big) \Bigg), \\
\label{eq:w1I}\left\langle \frac{\partial V}{\partial w_{1I}^+} \right\rangle &= \frac{1}{2} \Bigg( \lambda_7 \Big( \text{Im}(v_{cb2})\big(\text{Re}(v_1)\text{Re}(v_2) + \text{Im}(v_1)\text{Im}(v_2)\big) + \text{Re}(v_{cb2})\big(\text{Re}(v_2)\text{Im}(v_1) - \text{Re}(v_1)\text{Im}(v_2)\big) \Big) \nonumber \\
&\quad - 2\,\text{Re}(m_{12}^2)\text{Im}(v_{cb2}) - 2\,\text{Im}(m_{12}^2)\text{Re}(v_{cb2}) \nonumber \\
&\quad + 2\,\text{Re}(\lambda_{10}) \Big( 2 v_{cb1}\text{Re}(v_{cb2})\text{Im}(v_{cb2}) + \text{Im}(v_{cb2})\big(\text{Re}(v_1)\text{Re}(v_2) + \text{Im}(v_1)\text{Im}(v_2)\big) \nonumber \\
&\quad + \text{Re}(v_{cb2})\big(\text{Re}(v_1)\text{Im}(v_2) - \text{Re}(v_2)\text{Im}(v_1)\big) \Big) + 2\,\text{Im}(\lambda_{10}) \Big( v_{cb1}\big(\text{Re}(v_{cb2})^2 - \text{Im}(v_{cb2})^2\big) \nonumber \\
&\quad + \text{Re}(v_{cb2})\big(\text{Re}(v_1)\text{Re}(v_2) + \text{Im}(v_1)\text{Im}(v_2)\big) + \text{Im}(v_{cb2})\big(\text{Re}(v_2)\text{Im}(v_1) - \text{Re}(v_1)\text{Im}(v_2)\big) \Big) \Bigg), \\
\label{eq:y2}\left\langle \frac{\partial V}{\partial y_2} \right\rangle &= \frac{1}{2} \Bigg( \text{Re}(v_2) \Big( 2 m_{22}^2 + (\lambda_6 + \lambda_9) v^2 + 2 \lambda_2 \big(\text{Re}(v_2)^2 + \text{Im}(v_2)^2 + \text{Re}(v_{cb2})^2 + \text{Im}(v_{cb2})^2\big) \nonumber \\
&\quad + \lambda_4 \big(\text{Re}(v_1)^2 + \text{Im}(v_1)^2 + v_{cb1}^2\big) + \lambda_7 \big(\text{Re}(v_1)^2 + \text{Im}(v_1)^2\big) \Big) \nonumber \\
&\quad + \lambda_7 v_{cb1} \big(\text{Re}(v_1)\text{Re}(v_{cb2}) - \text{Im}(v_1)\text{Im}(v_{cb2})\big) - 2\,\text{Re}(m_{12}^2)\text{Re}(v_1) - 2\,\text{Im}(m_{12}^2)\text{Im}(v_1) \nonumber \\
&\quad + 2\,\text{Re}(\lambda_{10}) \Big(\text{Re}(v_2)\big(\text{Re}(v_1)^2 - \text{Im}(v_1)^2\big) + 2\,\text{Re}(v_1)\text{Im}(v_1)\text{Im}(v_2) \nonumber \\
&\quad + v_{cb1}\big(\text{Re}(v_1)\text{Re}(v_{cb2}) + \text{Im}(v_1)\text{Im}(v_{cb2})\big)\Big) + 2\,\text{Im}(\lambda_{10}) \Big(-\text{Im}(v_2)\big(\text{Re}(v_1)^2 - \text{Im}(v_1)^2\big) \nonumber \\
&\quad + 2\,\text{Re}(v_1)\text{Re}(v_2)\text{Im}(v_1) + v_{cb1}\big(\text{Im}(v_1)\text{Re}(v_{cb2}) - \text{Re}(v_1)\text{Im}(v_{cb2})\big)\Big) \nonumber \\
&\quad + 2 v^2 \big(\text{Re}(\lambda_{12})\text{Re}(v_2) + \text{Im}(\lambda_{12})\text{Im}(v_2)\big) \Bigg), \\
\label{eq:z2}\left\langle \frac{\partial V}{\partial z_2} \right\rangle &= \frac{1}{2} \Bigg( \text{Im}(v_2) \Big( 2 m_{22}^2 + (\lambda_6 + \lambda_9) v^2 + 2 \lambda_2 \big(\text{Re}(v_2)^2 + \text{Im}(v_2)^2 + \text{Re}(v_{cb2})^2 + \text{Im}(v_{cb2})^2\big) \nonumber \\
&\quad + \lambda_4 \big(\text{Re}(v_1)^2 + \text{Im}(v_1)^2 + v_{cb1}^2\big) + \lambda_7 \big(\text{Re}(v_1)^2 + \text{Im}(v_1)^2\big) \Big) \nonumber \\
&\quad + \lambda_7 v_{cb1} \big(\text{Im}(v_1)\text{Re}(v_{cb2}) + \text{Re}(v_1)\text{Im}(v_{cb2})\big) - 2\,\text{Re}(m_{12}^2)\text{Im}(v_1) + 2\,\text{Im}(m_{12}^2)\text{Re}(v_1) \nonumber \\
&\quad + 2\,\text{Re}(\lambda_{10}) \Big(-\text{Im}(v_2)\big(\text{Re}(v_1)^2 - \text{Im}(v_1)^2\big) + 2\,\text{Re}(v_1)\text{Re}(v_2)\text{Im}(v_1) \nonumber \\
&\quad + v_{cb1}\big(\text{Im}(v_1)\text{Re}(v_{cb2}) - \text{Re}(v_1)\text{Im}(v_{cb2})\big)\Big) - 2\,\text{Im}(\lambda_{10}) \Big(\text{Re}(v_2)\big(\text{Re}(v_1)^2 - \text{Im}(v_1)^2\big) \nonumber \\
&\quad + 2\,\text{Re}(v_1)\text{Im}(v_1)\text{Im}(v_2) + v_{cb1}\big(\text{Re}(v_1)\text{Re}(v_{cb2}) + \text{Im}(v_1)\text{Im}(v_{cb2})\big)\Big) \nonumber \\
&\quad + 2 v^2 \big(-\text{Re}(\lambda_{12})\text{Im}(v_2) + \text{Im}(\lambda_{12})\text{Re}(v_2)\big) \Bigg), \\
\label{eq:w2R}\left\langle \frac{\partial V}{\partial w_{2R}^+} \right\rangle &= \frac{1}{2} \Bigg( \text{Re}(v_{cb2}) \Big( 2 m_{22}^2 + \lambda_6 v^2 + \lambda_4 \big(\text{Re}(v_1)^2 + \text{Im}(v_1)^2 + v_{cb1}^2\big) \nonumber \\
&\quad + 2 \lambda_2 \big(\text{Re}(v_2)^2 + \text{Im}(v_2)^2 + \text{Re}(v_{cb2})^2 + \text{Im}(v_{cb2})^2\big) \Big) - 2\,\text{Re}(m_{12}^2) v_{cb1} \nonumber \\
&\quad + \big(\lambda_7 + 2\,\text{Re}(\lambda_{10})\big) v_{cb1} \big(\text{Re}(v_1)\text{Re}(v_2) + \text{Im}(v_1)\text{Im}(v_2) + v_{cb1}\text{Re}(v_{cb2})\big) \nonumber \\
&\quad + 2\,\text{Im}(\lambda_{10}) v_{cb1} \big(\text{Re}(v_2)\text{Im}(v_1) - \text{Re}(v_1)\text{Im}(v_2) - v_{cb1}\text{Im}(v_{cb2})\big) \Bigg), \\
\label{eq:w2I}\left\langle \frac{\partial V}{\partial w_{2I}^+} \right\rangle &= \frac{1}{2} \Bigg( \text{Im}(v_{cb2}) \Big( 2 m_{22}^2 + \lambda_6 v^2 + \lambda_4 \big(\text{Re}(v_1)^2 + \text{Im}(v_1)^2 + v_{cb1}^2\big) \nonumber \\
&\quad + 2 \lambda_2 \big(\text{Re}(v_2)^2 + \text{Im}(v_2)^2 + \text{Re}(v_{cb2})^2 + \text{Im}(v_{cb2})^2\big) \Big) + 2\,\text{Im}(m_{12}^2) v_{cb1} \nonumber \\
&\quad + \big(\lambda_7 - 2\,\text{Re}(\lambda_{10})\big) v_{cb1} \big(v_{cb1}\text{Im}(v_{cb2}) + \text{Re}(v_1)\text{Im}(v_2) - \text{Re}(v_2)\text{Im}(v_1)\big) \nonumber \\
&\quad - 2\,\text{Im}(\lambda_{10}) v_{cb1} \big(\text{Re}(v_1)\text{Re}(v_2) + \text{Im}(v_1)\text{Im}(v_2) + v_{cb1}\text{Re}(v_{cb2})\big) \Bigg), \\
\label{eq:h}\left\langle \frac{\partial V}{\partial h} \right\rangle &= \frac{1}{2} v \Bigg( 2 m_{33}^2 + 2 \lambda_3 v^2 + \lambda_5 \big(\text{Re}(v_1)^2 + \text{Im}(v_1)^2 + v_{cb1}^2\big) + \lambda_8 \big(\text{Re}(v_1)^2 + \text{Im}(v_1)^2\big) \nonumber \\
&\quad + \lambda_6 \big(\text{Re}(v_2)^2 + \text{Im}(v_2)^2 + \text{Re}(v_{cb2})^2 + \text{Im}(v_{cb2})^2\big) + \lambda_9 \big(\text{Re}(v_2)^2 + \text{Im}(v_2)^2\big) \nonumber \\
&\quad + 2\,\text{Re}(\lambda_{11}) \big(\text{Re}(v_1)^2 - \text{Im}(v_1)^2\big) + 2\,\text{Re}(\lambda_{12}) \big(\text{Re}(v_2)^2 - \text{Im}(v_2)^2\big) \nonumber \\
&\quad + 4\,\text{Im}(\lambda_{11})\text{Re}(v_1)\text{Im}(v_1) + 4\,\text{Im}(\lambda_{12})\text{Re}(v_2)\text{Im}(v_2) \Bigg), \\
\label{eq:G0}\left\langle \frac{\partial V}{\partial G^0} \right\rangle &= v \Big( 2\,\text{Re}(\lambda_{11})\text{Re}(v_1)\text{Im}(v_1) + 2\,\text{Re}(\lambda_{12})\text{Re}(v_2)\text{Im}(v_2) \nonumber \\
&\quad + \text{Im}(\lambda_{11}) \big(-\text{Re}(v_1)^2 + \text{Im}(v_1)^2\big) + \text{Im}(\lambda_{12}) \big(-\text{Re}(v_2)^2 + \text{Im}(v_2)^2\big) \Big), \\
\label{eq:GplusR}\left\langle \frac{\partial V}{\partial G_R^+} \right\rangle &= \frac{1}{2} v \Big( v_{cb1} \big((\lambda_8 + 2\,\text{Re}(\lambda_{11}))\text{Re}(v_1) + 2\,\text{Im}(\lambda_{11})\text{Im}(v_1)\big) \nonumber \\
&\quad + \text{Re}(v_{cb2}) \big((\lambda_9 + 2\,\text{Re}(\lambda_{12}))\text{Re}(v_2) + 2\,\text{Im}(\lambda_{12})\text{Im}(v_2)\big) \nonumber \\
&\quad + \text{Im}(v_{cb2}) \big((\lambda_9 - 2\,\text{Re}(\lambda_{12}))\text{Im}(v_2) + 2\,\text{Im}(\lambda_{12})\text{Re}(v_2)\big) \Big), \\
\label{eq:GplusI}\left\langle \frac{\partial V}{\partial G_I^+} \right\rangle &= \frac{1}{2} v \Big( -v_{cb1} \big((\lambda_8 - 2\,\text{Re}(\lambda_{11}))\text{Im}(v_1) + 2\,\text{Im}(\lambda_{11})\text{Re}(v_1)\big) \nonumber \\
&\quad - \text{Re}(v_{cb2}) \big((\lambda_9 - 2\,\text{Re}(\lambda_{12}))\text{Im}(v_2) + 2\,\text{Im}(\lambda_{12})\text{Re}(v_2)\big) \nonumber \\
&\quad + \text{Im}(v_{cb2}) \big((\lambda_9 + 2\,\text{Re}(\lambda_{12}))\text{Re}(v_2) + 2\,\text{Im}(\lambda_{12})\text{Im}(v_2)\big) \Big).
\end{align}
Unless $m_{12}^2 = 0$, Eqs.~\eqref{eq:y1}--\eqref{eq:w2I} imply that $\langle\Phi_1\rangle = 0 \Leftrightarrow \langle\Phi_2\rangle = 0$ (i.e., $v_1 = v_{cb1} = 0 \Leftrightarrow v_2 = v_{cb2} = 0$), independently of $v$ and of the quartic couplings. More generally, whenever $v_{cb1} v_{cb2} = 0$ (in particular, for all charge-preserving configurations, $v_{cb1} = v_{cb2} = 0$), Eqs.~\eqref{eq:y1}, \eqref{eq:z1}, \eqref{eq:y2}, and \eqref{eq:z2} imply $v_1 = 0 \Leftrightarrow v_2 = 0$; conversely, whenever $v_1 = 0$ or $v_2 = 0$, Eqs.~\eqref{eq:w1R}, \eqref{eq:w1I}, \eqref{eq:w2R}, and \eqref{eq:w2I} imply $v_{cb1} = 0 \Leftrightarrow v_{cb2} = 0$. For vacua with $v \neq 0$, $m_{12}^2 \neq 0$, and generic quartic couplings ($\lambda_8^2 \neq 4|\lambda_{11}|^2$ and $\lambda_9^2 \neq 4|\lambda_{12}|^2$), one obtains $v_{cb1} = 0 \Leftrightarrow v_{cb2} = 0$ and $v_1 = 0 \Leftrightarrow v_2 = 0$.

For $v = 0$, Eqs.~\eqref{eq:h}--\eqref{eq:GplusI} are satisfied identically. We may combine the eight remaining stationarity conditions,
Eqs.~\eqref{eq:y1}--\eqref{eq:w2I},
into the form
\begin{equation}\label{eq:v0_matrix}
  \begin{pmatrix}
    v_{cb1} & v_{cb2} \\
    v_1 & v_2
  \end{pmatrix}
  \begin{pmatrix}
    A & B^* \\
    B & C
  \end{pmatrix}
  = 0,
\end{equation}
where $A = 2 m_{11}^2 + 4\lambda_1 p_{11} + 2\lambda_4 p_{22}$, $C = 2 m_{22}^2 + 4\lambda_2 p_{22} + 2\lambda_4 p_{11}$, and $B = -2 m_{12}^2 + 2\lambda_7 p_{12}^* + 4\lambda_{10} p_{12}$, with $p_{11} = \frac{1}{2}(v_{cb1}^2 + |v_1|^2)$, $p_{22} = \frac{1}{2}(|v_{cb2}|^2 + |v_2|^2)$, and $p_{12} = \frac{1}{2}(v_{cb1} v_{cb2} + v_1^* v_2)$. The solutions of Eq.~\eqref{eq:v0_matrix} separate algebraically according to the determinant $\Delta \equiv v_{cb1} v_2 - v_1 v_{cb2}$, which satisfies $|\Delta|^2 = 4(p_{11} p_{22} - |p_{12}|^2)$. For $\Delta = 0$, we can obtain the trivial case, where all vevs are 0, and, if not, then $\langle \Phi_2 \rangle_0 = \zeta\,\langle \Phi_1 \rangle_0$ for $ (\zeta \in \mathbb{C}\setminus\{0\})$. Solving these equations, combined with the previous $v$ independent conditions and assuming general quartic couplings, we arrive at three nonphysical vacua. These conditions allow us to impose restrictions on the types of minima this model may have; the resulting possible vacua are the following.
\allowdisplaybreaks
\begin{align}
\mathcal{N}_0 \to \langle \Phi_1 \rangle_0 &=
\begin{pmatrix}
0 \\
0
\end{pmatrix}, \;
\langle \Phi_2 \rangle_0 =
\begin{pmatrix}
0 \\
0
\end{pmatrix}, \;
\langle \Phi_3 \rangle_0 =
\begin{pmatrix}
0 \\
\frac{v}{\sqrt{2}}
\end{pmatrix}, \\[4pt]
\mathcal{N} \to \langle \Phi_1 \rangle_0 &= \frac{1}{\sqrt{2}}
\begin{pmatrix}
0 \\
\text{Re}(v_1) + i\,\text{Im}(v_1)
\end{pmatrix}, \;
\langle \Phi_2 \rangle_0 = \frac{1}{\sqrt{2}}
\begin{pmatrix}
0 \\
\text{Re}(v_2) + i\,\text{Im}(v_2)
\end{pmatrix}, \nonumber \\
&\quad \langle \Phi_3 \rangle_0 =
\begin{pmatrix}
0 \\
\frac{v}{\sqrt{2}}
\end{pmatrix}, \\[4pt]
\mathcal{N}_{R12} \to \langle \Phi_1 \rangle_0 &= \frac{1}{\sqrt{2}}
\begin{pmatrix}
0 \\
\text{Re}(v_1)
\end{pmatrix}, \;
\langle \Phi_2 \rangle_0 = \frac{1}{\sqrt{2}}
\begin{pmatrix}
0 \\
\text{Re}(v_2)
\end{pmatrix}, \;
\langle \Phi_3 \rangle_0 =
\begin{pmatrix}
0 \\
\frac{v}{\sqrt{2}}
\end{pmatrix}, \\[4pt]
\mathcal{N}_{I12} \to \langle \Phi_1 \rangle_0 &= \frac{1}{\sqrt{2}}
\begin{pmatrix}
0 \\
i\,\text{Im}(v_1)
\end{pmatrix}, \;
\langle \Phi_2 \rangle_0 = \frac{1}{\sqrt{2}}
\begin{pmatrix}
0 \\
i\,\text{Im}(v_2)
\end{pmatrix}, \;
\langle \Phi_3 \rangle_0 =
\begin{pmatrix}
0 \\
\frac{v}{\sqrt{2}}
\end{pmatrix}, \\[4pt]
\mathcal{CB}_0 \to \langle \Phi_1 \rangle_0 &= \frac{1}{\sqrt{2}}
\begin{pmatrix}
v_{cb1} \\
0
\end{pmatrix}, \;
\langle \Phi_2 \rangle_0 = \frac{1}{\sqrt{2}}
\begin{pmatrix}
\text{Re}(v_{cb2}) + i\,\text{Im}(v_{cb2}) \\
0
\end{pmatrix}, \;
\langle \Phi_3 \rangle_0 =
\begin{pmatrix}
0 \\
\frac{v}{\sqrt{2}}
\end{pmatrix}, \\[4pt]
\mathcal{CB} \to \langle \Phi_1 \rangle_0 &= \frac{1}{\sqrt{2}}
\begin{pmatrix}
v_{cb1} \\
\text{Re}(v_1) + i\,\text{Im}(v_1)
\end{pmatrix}, \;
\langle \Phi_2 \rangle_0 = \frac{1}{\sqrt{2}}
\begin{pmatrix}
\text{Re}(v_{cb2}) + i\,\text{Im}(v_{cb2}) \\
\text{Re}(v_2) + i\,\text{Im}(v_2)
\end{pmatrix}, \nonumber \\
&\quad \langle \Phi_3 \rangle_0 =
\begin{pmatrix}
0 \\
\frac{v}{\sqrt{2}}
\end{pmatrix}, \\[4pt]
\mathcal{CB}_{R12} \to \langle \Phi_1 \rangle_0 &= \frac{1}{\sqrt{2}}
\begin{pmatrix}
v_{cb1} \\
\text{Re}(v_1)
\end{pmatrix}, \;
\langle \Phi_2 \rangle_0 = \frac{1}{\sqrt{2}}
\begin{pmatrix}
\text{Re}(v_{cb2}) + i\,\text{Im}(v_{cb2}) \\
\text{Re}(v_2)
\end{pmatrix}, \nonumber \\
&\quad \langle \Phi_3 \rangle_0 =
\begin{pmatrix}
0 \\
\frac{v}{\sqrt{2}}
\end{pmatrix}, \\[4pt]
\mathcal{CB}_{I12} \to \langle \Phi_1 \rangle_0 &= \frac{1}{\sqrt{2}}
\begin{pmatrix}
v_{cb1} \\
i\,\text{Im}(v_1)
\end{pmatrix}, \;
\langle \Phi_2 \rangle_0 = \frac{1}{\sqrt{2}}
\begin{pmatrix}
\text{Re}(v_{cb2}) + i\,\text{Im}(v_{cb2}) \\
i\,\text{Im}(v_2)
\end{pmatrix}, \nonumber \\
&\quad \langle \Phi_3 \rangle_0 =
\begin{pmatrix}
0 \\
\frac{v}{\sqrt{2}}
\end{pmatrix}, \\[4pt]
\mathcal{O} \to \langle \Phi_1 \rangle_0 &=
\begin{pmatrix}
0 \\
0
\end{pmatrix}, \;
\langle \Phi_2 \rangle_0 =
\begin{pmatrix}
0 \\
0
\end{pmatrix}, \;
\langle \Phi_3 \rangle_0 =
\begin{pmatrix}
0 \\
0
\end{pmatrix}, \\[4pt]
\mathcal{N}^{(0)} \to \langle \Phi_1 \rangle_0 &= \frac{1}{\sqrt{2}}
\begin{pmatrix}
v_{cb1} \\
\text{Re}(v_1) + i\,\text{Im}(v_1)
\end{pmatrix}, \;
\langle \Phi_2 \rangle_0 = \zeta\,\langle \Phi_1 \rangle_0 \;\; (\zeta \in \mathbb{C}\setminus\{0\}), \;
\langle \Phi_3 \rangle_0 =
\begin{pmatrix}
0 \\
0
\end{pmatrix}, \\[4pt]
\mathcal{CB}^{(0)} \to \langle \Phi_1 \rangle_0 &= \frac{1}{\sqrt{2}}
\begin{pmatrix}
v_{cb1} \\
\text{Re}(v_1) + i\,\text{Im}(v_1)
\end{pmatrix}, \;
\langle \Phi_2 \rangle_0 = \frac{1}{\sqrt{2}}
\begin{pmatrix}
\text{Re}(v_{cb2}) + i\,\text{Im}(v_{cb2}) \\
\text{Re}(v_2) + i\,\text{Im}(v_2)
\end{pmatrix}, \nonumber \\
&\quad \langle \Phi_3 \rangle_0 =
\begin{pmatrix}
0 \\
0
\end{pmatrix}, \quad \text{with } \Delta \equiv v_{cb1} v_2 - v_1 v_{cb2} \neq 0.
\end{align}

To compare the different minima, we use the bilinear formalism, described in  \cite{Maniatis:2014oza}, and applied to the N2HDM in Ref.~\cite{Ferreira:2019iqb}, to the 2HDMS in Ref.~\cite{Lahiri:2024rya}, and to the 2HDM2S in Ref.~\cite{Boto:2025mmn}, for instance. The relevant bilinears for this work are the following.
\begin{align}
K_0 &= \sqrt{\frac{2}{3}} (\Phi_1^\dagger \Phi_1 + \Phi_2^\dagger \Phi_2 + \Phi_3^\dagger \Phi_3), \\
K_1 &= \Phi_1^\dagger \Phi_2 + \Phi_2^\dagger \Phi_1, \quad
K_2 = i (\Phi_2^\dagger \Phi_1 - \Phi_1^\dagger \Phi_2), \\
K_3 &= \Phi_1^\dagger \Phi_1 - \Phi_2^\dagger \Phi_2, \quad
K_4 = \Phi_1^\dagger \Phi_3 + \Phi_3^\dagger \Phi_1, \\
K_5 &= i (\Phi_3^\dagger \Phi_1 - \Phi_1^\dagger \Phi_3), K_6 = \Phi_2^\dagger \Phi_3 + \Phi_3^\dagger \Phi_2,\\
K_7 &= i (\Phi_3^\dagger \Phi_2 - \Phi_2^\dagger \Phi_3), \\
K_8 &= \frac{1}{\sqrt{3}} (\Phi_1^\dagger \Phi_1 + \Phi_2^\dagger \Phi_2 - 2 \Phi_3^\dagger \Phi_3).
\end{align}
We also define the vector
\begin{equation}
\footnotesize
\xi = \left( 
\frac{m_{11}^2 + m_{22}^2 + m_{33}^2}{\sqrt{6}}, \; 
-\text{Re}(m_{12}^2), \; 
\text{Im}(m_{12}^2), \; 
\frac{m_{11}^2 - m_{22}^2}{2}, \; 
0, \; 
0, \; 
0, \; 
0, \; 
\frac{m_{11}^2 + m_{22}^2 - 2 m_{33}^2}{2\sqrt{3}} 
\right)^T
\end{equation}
and the matrix
\begin{equation}
\resizebox{\hsize}{!}{$
\tilde{E} = \left(
\begin{array}{ccccccccc}
 \frac{\lambda_1 + \lambda_2 + \lambda_3 + \lambda_4 + \lambda_5 + \lambda_6}{6} & 0 & 0 & \frac{2\lambda_1 - 2\lambda_2 + \lambda_5 - \lambda_6}{4\sqrt{6}} & 0 & 0 & 0 & 0 & \frac{2\lambda_1 + 2\lambda_2 - 4\lambda_3 + 2\lambda_4 - \lambda_5 - \lambda_6}{12\sqrt{2}} \\
 0 & \frac{\lambda_7 + 2\,\text{Re}(\lambda_{10})}{4} & -\frac{\text{Im}(\lambda_{10})}{2} & 0 & 0 & 0 & 0 & 0 & 0 \\
 0 & -\frac{\text{Im}(\lambda_{10})}{2} & \frac{\lambda_7 - 2\,\text{Re}(\lambda_{10})}{4} & 0 & 0 & 0 & 0 & 0 & 0 \\
 \frac{2\lambda_1 - 2\lambda_2 + \lambda_5 - \lambda_6}{4\sqrt{6}} & 0 & 0 & \frac{\lambda_1 + \lambda_2 - \lambda_4}{4} & 0 & 0 & 0 & 0 & \frac{\lambda_1 - \lambda_2 - \lambda_5 + \lambda_6}{4\sqrt{3}} \\
 0 & 0 & 0 & 0 & \frac{\lambda_8 + 2\,\text{Re}(\lambda_{11})}{4} & -\frac{\text{Im}(\lambda_{11})}{2} & 0 & 0 & 0 \\
 0 & 0 & 0 & 0 & -\frac{\text{Im}(\lambda_{11})}{2} & \frac{\lambda_8 - 2\,\text{Re}(\lambda_{11})}{4} & 0 & 0 & 0 \\
 0 & 0 & 0 & 0 & 0 & 0 & \frac{\lambda_9 + 2\,\text{Re}(\lambda_{12})}{4} & -\frac{\text{Im}(\lambda_{12})}{2} & 0 \\
 0 & 0 & 0 & 0 & 0 & 0 & -\frac{\text{Im}(\lambda_{12})}{2} & \frac{\lambda_9 - 2\,\text{Re}(\lambda_{12})}{4} & 0 \\
 \frac{2\lambda_1 + 2\lambda_2 - 4\lambda_3 + 2\lambda_4 - \lambda_5 - \lambda_6}{12\sqrt{2}} & 0 & 0 & \frac{\lambda_1 - \lambda_2 - \lambda_5 + \lambda_6}{4\sqrt{3}} & 0 & 0 & 0 & 0 & \frac{\lambda_1 + \lambda_2 + 4\lambda_3 + \lambda_4 - 2(\lambda_5 + \lambda_6)}{12} \\
\end{array}
\right)
$},
\end{equation}
so that the potential may be written as
\begin{equation}
    V = \xi^T K + K^T \tilde{E}K,
\end{equation}
where K is the vector of the bilinears. We also make use of the vector
\begin{equation}
    V' = \frac{\partial V}{\partial K^T} = \xi + 2 \tilde{E} K,
\end{equation}
so that, at a stationary point $i$, the potential is
\begin{equation}\label{eq:potentialmin}
    V_i = \frac{1}{2}\xi^T \langle K \rangle _i = - \langle K \rangle _i ^T \tilde{E} \langle K \rangle _i.
\end{equation}
The procedure for finding the stability conditions between two stationary points $i$ and $j$ is as follows. The inner product between $K_i$ and $V'_j$ yields
\begin{equation}\label{eq:kv}
\langle K \rangle_i^T V'_j = \langle K \rangle_i^T \xi + 2\langle K \rangle_i^T \tilde{E} \langle K \rangle_j,
\end{equation}
and the inner product between $K_j$ and $V'_i$ results in
\begin{equation}\label{eq:vk}
\langle K \rangle_j^T V'_i = \langle K \rangle_j^T \xi + 2\langle K \rangle_j^T \tilde{E} \langle K \rangle_i.
\end{equation}
From Eq. \eqref{eq:potentialmin}, one can write
\begin{equation}
\langle K \rangle_i^T \xi = 2V_i, \quad \langle K \rangle_j^T \xi = 2V_j,
\end{equation}
and, since $\tilde{E}$ is symmetric, combining Eqs.~\eqref{eq:kv} and \eqref{eq:vk} results in
\begin{equation}
V_i - V_j =  \frac{1}{2}\left(\langle K \rangle_i^T V'_j - \langle K \rangle_j^T V'_i \right).
\end{equation}
We now have the tools to compare our minimum with the other vacua. The resulting equations are the following\footnote{We considered that the vevs coming from $V_i$ were $v'$ instead of $v$.}.
\allowdisplaybreaks
\begin{align}
V_{\mathcal{N}} - V_{\mathcal{N}_0} &= \frac{1}{4}\Big(\text{Re}(v'_1)^2 m_{11}^2 + \text{Im}(v'_1)^2 m_{11}^2 + \text{Re}(v'_2)^2 m_{22}^2 + \text{Im}(v'_2)^2 m_{22}^2 + \nonumber \\
&\quad + m_{33}^2 (v^{\prime 2} - v^2) - 2\big(\text{Re}(v'_1)\text{Re}(v'_2) + \text{Im}(v'_1)\text{Im}(v'_2)\big)\text{Re}(m_{12}^2) + \nonumber \\
&\quad + 2\big(\text{Re}(v'_1)\text{Im}(v'_2) - \text{Re}(v'_2)\text{Im}(v'_1)\big)\text{Im}(m_{12}^2)\Big), \\
V_{\mathcal{N}_{R12}} - V_{\mathcal{N}_0} &= \frac{1}{4}\Big(\text{Re}(v'_1)^2 m_{11}^2 + \text{Re}(v'_2)^2 m_{22}^2 + m_{33}^2 (v^{\prime 2} - v^2)  \nonumber \\
&\quad - 2\text{Re}(v'_1)\text{Re}(v'_2)\text{Re}(m_{12}^2)\Big), \\
V_{\mathcal{N}_{I12}} - V_{\mathcal{N}_0} &= \frac{1}{4}\Big(\text{Im}(v'_1)^2 m_{11}^2 + \text{Im}(v'_2)^2 m_{22}^2 + m_{33}^2 (v^{\prime 2} - v^2)  \nonumber \\
&\quad - 2\text{Im}(v'_1)\text{Im}(v'_2)\text{Re}(m_{12}^2)\Big), \\
V_{\mathcal{CB}_0} - V_{\mathcal{N}_0} &= \frac{1}{4}\Big(v_{cb1}^{\prime 2} m_{11}^2 + \text{Re}(v'_{cb2})^2 m_{22}^2 + \text{Im}(v'_{cb2})^2 m_{22}^2 + m_{33}^2 (v^{\prime 2} - v^2)  \nonumber \\
&\quad - 2 v'_{cb1}\text{Re}(v'_{cb2})\text{Re}(m_{12}^2) + 2 v'_{cb1}\text{Im}(v'_{cb2})\text{Im}(m_{12}^2)\Big), \\
V_{\mathcal{CB}} - V_{\mathcal{N}_0} &= \frac{1}{4}\Big(\text{Re}(v'_1)^2 m_{11}^2 + \text{Im}(v'_1)^2 m_{11}^2 + v_{cb1}^{\prime 2} m_{11}^2 + \text{Re}(v'_2)^2 m_{22}^2 + \nonumber \\
&\quad + \text{Im}(v'_2)^2 m_{22}^2 + \text{Re}(v'_{cb2})^2 m_{22}^2 + \text{Im}(v'_{cb2})^2 m_{22}^2 + m_{33}^2 (v^{\prime 2} - v^2)  \nonumber \\
&\quad - 2\big(\text{Re}(v'_1)\text{Re}(v'_2) + \text{Im}(v'_1)\text{Im}(v'_2) + v'_{cb1}\text{Re}(v'_{cb2})\big)\text{Re}(m_{12}^2) + \nonumber \\
&\quad + 2\big(\text{Re}(v'_1)\text{Im}(v'_2) - \text{Re}(v'_2)\text{Im}(v'_1) + v'_{cb1}\text{Im}(v'_{cb2})\big)\text{Im}(m_{12}^2)\Big), \\
V_{\mathcal{CB}_{R12}} - V_{\mathcal{N}_0} &= \frac{1}{4}\Big(\text{Re}(v'_1)^2 m_{11}^2 + v_{cb1}^{\prime 2} m_{11}^2 + \text{Re}(v'_2)^2 m_{22}^2 + \text{Re}(v'_{cb2})^2 m_{22}^2 + \nonumber \\
&\quad + \text{Im}(v'_{cb2})^2 m_{22}^2 + m_{33}^2 (v^{\prime 2} - v^2) - 2\big(\text{Re}(v'_1)\text{Re}(v'_2) + v'_{cb1}\text{Re}(v'_{cb2})\big)\text{Re}(m_{12}^2) + \nonumber \\
&\quad + 2 v'_{cb1}\text{Im}(v'_{cb2})\text{Im}(m_{12}^2)\Big), \\
V_{\mathcal{CB}_{I12}} - V_{\mathcal{N}_0} &= \frac{1}{4}\Big(\text{Im}(v'_1)^2 m_{11}^2 + v_{cb1}^{\prime 2} m_{11}^2 + \text{Im}(v'_2)^2 m_{22}^2 + \text{Re}(v'_{cb2})^2 m_{22}^2 + \nonumber \\
&\quad + \text{Im}(v'_{cb2})^2 m_{22}^2 + m_{33}^2 (v^{\prime 2} - v^2) - 2\big(\text{Im}(v'_1)\text{Im}(v'_2) + v'_{cb1}\text{Re}(v'_{cb2})\big)\text{Re}(m_{12}^2) + \nonumber \\
&\quad + 2 v'_{cb1}\text{Im}(v'_{cb2})\text{Im}(m_{12}^2)\Big), \\
V_{\mathcal{N}^{(0)}} - V_{\mathcal{N}_0} &= \frac{1}{4}\Big(\text{Re}(v'_1)^2 m_{11}^2 + \text{Im}(v'_1)^2 m_{11}^2 + \text{Re}(v'_2)^2 m_{22}^2 + \text{Im}(v'_2)^2 m_{22}^2  \nonumber \\
&\quad - m_{33}^2 v^2 - 2\big(\text{Re}(v'_1)\text{Re}(v'_2) + \text{Im}(v'_1)\text{Im}(v'_2)\big)\text{Re}(m_{12}^2) + \nonumber \\
&\quad + 2\big(\text{Re}(v'_1)\text{Im}(v'_2) - \text{Re}(v'_2)\text{Im}(v'_1)\big)\text{Im}(m_{12}^2)\Big), \\
V_{\mathcal{CB}^{(0)}} - V_{\mathcal{N}_0} &= \frac{1}{4}\Big(\text{Re}(v'_1)^2 m_{11}^2 + \text{Im}(v'_1)^2 m_{11}^2 + v_{cb1}^{\prime 2} m_{11}^2 + \text{Re}(v'_2)^2 m_{22}^2 + \nonumber \\
&\quad + \text{Im}(v'_2)^2 m_{22}^2 + \text{Re}(v'_{cb2})^2 m_{22}^2 + \text{Im}(v'_{cb2})^2 m_{22}^2 - m_{33}^2 v^2  \nonumber \\
&\quad - 2\big(\text{Re}(v'_1)\text{Re}(v'_2) + \text{Im}(v'_1)\text{Im}(v'_2) + v'_{cb1}\text{Re}(v'_{cb2})\big)\text{Re}(m_{12}^2) + \nonumber \\
&\quad + 2\big(\text{Re}(v'_1)\text{Im}(v'_2) - \text{Re}(v'_2)\text{Im}(v'_1) + v'_{cb1}\text{Im}(v'_{cb2})\big)\text{Im}(m_{12}^2)\Big).
\end{align}

\section{Perturbative unitarity \label{pert_uni}}

To derive the unitarity bounds for this model, we follow Ref.~\cite{Lopes:2025krb}. Using their definition of possible non-redundant states, given in their Table I, the nonzero scattering matrices for this model are given by\footnote{The basis of two particle states is defined by charge, hypercharge and total isospin, $|Q,Y,T\rangle$.}:
\begin{equation}\small
   M_{| 2,1,1 \rangle}= \left(
\begin{array}{cccccc}
 2 \lambda_2 & 2 \lambda_{10}^* & 2 \lambda_{12} & 0 & 0 & 0 \\
 2 \lambda_{10} & 2 \lambda_1 & 2 \lambda_{11} & 0 & 0 & 0 \\
 2 \lambda_{12}^* & 2 \lambda_{11}^* & 2 \lambda_3 & 0 & 0 & 0 \\
 0 & 0 & 0 & \lambda_5+\lambda_8 & 0 & 0 \\
 0 & 0 & 0 & 0 & \lambda_4+\lambda_7 & 0 \\
 0 & 0 & 0 & 0 & 0 & \lambda_6+\lambda_9 \\
\end{array}
\right),
\end{equation}
\vspace{1mm}
\begin{equation}\small
    M_{| 1,1,0 \rangle}=\left(
\begin{array}{ccc}
 \lambda_4-\lambda_7 & 0 & 0 \\
 0 & \lambda_5-\lambda_8 & 0 \\
 0 & 0 & \lambda_6-\lambda_9 \\
\end{array}
\right),
\end{equation}
\vspace{1mm}
\begin{equation}\small
   M_{| 1,0,1 \rangle}= \left(
\begin{array}{ccccccccc}
 2 \lambda_3 &  \lambda_8 &  \lambda_9 & 0 & 0 & 0 & 0 & 0 & 0 \\
  \lambda_8 & 2 \lambda_1 &  \lambda_7 & 0 & 0 & 0 & 0 & 0 & 0 \\
  \lambda_9 &  \lambda_7 & 2 \lambda_2 & 0 & 0 & 0 & 0 & 0 & 0 \\
 0 & 0 & 0 &  \lambda_6 & 2 \lambda_{12}^* & 0 & 0 & 0 & 0 \\
 0 & 0 & 0 & 2 \lambda_{12} &  \lambda_6 & 0 & 0 & 0 & 0 \\
 0 & 0 & 0 & 0 & 0 &  \lambda_4 & 2 \lambda_{10}^* & 0 & 0 \\
 0 & 0 & 0 & 0 & 0 & 2 \lambda_{10} &  \lambda_4 & 0 & 0 \\
 0 & 0 & 0 & 0 & 0 & 0 & 0 &  \lambda_5 & 2 \lambda_{11}^* \\
 0 & 0 & 0 & 0 & 0 & 0 & 0 & 2 \lambda_{11} &  \lambda_5 \\
\end{array}
\right),
\end{equation}
and
\begin{equation}
    M_{| 0,0,0 \rangle} = \text{diag}\left( \mathcal{M}_A, \mathcal{M}_B, \mathcal{M}_C, \mathcal{M}_D \right),
\end{equation}
where the constituent blocks are defined as follows:

\begin{subequations}
\allowdisplaybreaks
\begin{align}
    \mathcal{M}_A &= \left(
    \begin{array}{ccc}
     6 \lambda_{3} & 2 \lambda_{5}+\lambda_{8} & 2 \lambda_{6}+ \lambda_{9} \\
    2 \lambda_{5}+\lambda_{8} & 6 \lambda_{1} & 2 \lambda_{4}+\lambda_{7} \\
    2 \lambda_{6}+ \lambda_{9} & 2 \lambda_{4}+ \lambda_{7} & 6 \lambda_{2} \\
    \end{array}
    \right), \\[10pt]
    \mathcal{M}_B &= \left(
    \begin{array}{cc}
     \lambda_{6}+ 2 \lambda_{9} & 6 \lambda_{12}^* \\
     6 \lambda_{12} & \lambda_{6}+ 2 \lambda_{9} \\
    \end{array}
    \right), \\[10pt]
    \mathcal{M}_C &= \left(
    \begin{array}{cc}
      \lambda_{4}+ 2 \lambda_{7} & 6 \lambda_{10}^* \\
     6 \lambda_{10} & \lambda_{4}+ 2 \lambda_{7} \\
    \end{array}
    \right), \\[10pt]
    \mathcal{M}_D &= \left(
    \begin{array}{cc}
      \lambda_{5}+ 2 \lambda_{8} & 6 \lambda_{11}^* \\
     6 \lambda_{11} & \lambda_{5}+ 2 \lambda_{8} \\
    \end{array}
    \right).
\end{align}
\end{subequations}
With this, and using the method of the minors explained in
Ref.~\cite{Bento:2022vsb} for the $3\times3$ blocks,
we may write the unitarity bounds.

\bibliographystyle{JHEP}
\bibliography{ref}

\end{document}